\documentclass[11pt,a4paper]{article}%
\usepackage[T1]{fontenc}%
\usepackage{lmodern}%
\usepackage{microtype}%
\usepackage{caption}%
\usepackage{etoolbox}

\usepackage{amsmath}
\usepackage{amssymb}
\usepackage{booktabs}
\usepackage{graphicx}
\usepackage{xcolor}

\usepackage{hyperref}%
\hypersetup{colorlinks=true, linkcolor=blue!50!black, citecolor=blue!50!black,
            urlcolor=blue!50!black}%
\usepackage[capitalise,noabbrev]{cleveref}%

\AtBeginDocument{\frenchspacing}

\usepackage[backend=biber,style=numeric-comp,sorting=none,maxbibnames=10,giveninits=true,date=year,urldate=iso,seconds=true]{biblatex}
\graphicspath{{figures/}}

\DeclareGraphicsExtensions{.pdf,.png}
\newcommand{\fnfig}[4]{%
  \begin{figure}[t]%
    \centering%
    \includegraphics[width=#2\linewidth]{#1}%
    \caption{#3}%
    \label{#4}%
  \end{figure}%
}

\title{FlowNet: A Verifiable, Population-Scale Liquid-Democracy Tally
       over an $O(n)$ Byzantine-Fault-Tolerant Core}

\author{Christopher J. Jackett}%
\date{Preprint, December 2026}%
\AtBeginEnvironment{abstract}{%
  }%
\AtEndEnvironment{abstract}{%
  \par\medskip\noindent\parbox[t]{\linewidth}{\textbf{Keywords:}\ Byzantine
  fault tolerance, distributed systems security, verifiable voting, liquid
  democracy, weight concentration, threshold signatures, zero-knowledge
  proofs, scalable consensus}\par}%
\AtBeginDocument{%
  \hypersetup{pdftitle={FlowNet: A Verifiable, Population-Scale
              Liquid-Democracy Tally over an O(n)
              Byzantine-Fault-Tolerant Core},
              pdfauthor={Christopher J. Jackett},
              pdfsubject={Preprint, December 2026},%
              pdfkeywords={Byzantine fault tolerance, distributed systems
              security, verifiable voting, liquid democracy, weight
              concentration, threshold signatures, zero-knowledge proofs,
              scalable consensus}}%
}%

\makeatletter
  \patchcmd{\@maketitle}{\vskip 2em}{\vskip -1em}{}{\errmessage{arXiv title patch: top}}%
  \patchcmd{\@maketitle}{\vskip 1em}{\vskip .5em}{}{\errmessage{arXiv title patch: date}}%
  \patchcmd{\@maketitle}{\par\vskip 1.5em}{\par\vskip .5em}{}{\errmessage{arXiv title patch: foot}}%
\makeatother

\usepackage[a4paper,hmargin=27mm,top=27mm,bottom=30mm,footskip=12mm]{geometry}%

\begin{document}

\maketitle

\begin{abstract}
Liquid democracy lets each voter delegate their vote transitively, through a chain of trusted peers.
Running such a vote at population scale on Byzantine-fault-tolerant (BFT) infrastructure raises the question of whether delegation weight should help decide the consensus quorum, which risks handing it to whoever accumulates the most weight.
Existing designs either trust a tallier or recompute the tally in the clear, and none give a succinct proof that a tally of millions of voters is correct.
We present FlowNet, a permissioned BFT protocol that carries a verifiable tally of transitive delegation.
To our knowledge, it is the first to combine such a tally with a BFT core, a quorum that ignores delegation weight and $O(n)$ communication.
Against a static Byzantine adversary corrupting fewer than a third of the validators under partial synchrony, its goals are commit safety, a publicly verifiable tally and a quorum that delegated weight cannot buy.
Our evaluation found that such weight largely cannot decide a quorum safely, so FlowNet's quorum counts validators and never reads delegation weight, a separation we call the hard decouple.
A coalition holding half the seats and nearly all the delegated weight would command 0.909 of the quorum's authorising power if weight counted, but under the hard decouple it commands only its share of the seats, 0.500.
The tally travels as data over a conventional BFT core whose communication stays close to $O(n)$ in simulation, and whose commit safety is argued in general and model-checked exhaustively at the smallest Byzantine-tolerant size.
A Nova folding prover proved a one-million-voter tally in about 100 core-hours, and anyone with the published commitments can check it in about 1\,s, under the standard assumption for deep recursive proofs.
Our results suggest that delegation belongs outside the consensus quorum, verified in a layer above it.
\end{abstract}

\section{Introduction}
\label{sec:introduction}

Collective decision-making at scale forces a long-standing trade-off between the legitimacy of direct participation and the competence of delegated representation. Liquid democracy (LD) was proposed~\cite{ford_2002} to dissolve that trade-off by letting each participant either vote directly or transitively delegate their voting power to a trusted peer, who may in turn re-delegate it. Voting weight then flows through a delegation graph and accumulates where expertise and trust concentrate~\cite{kahng_2018,blum_2016,noel_2021}, an effect that has been measured in deployed platforms such as LiquidFeedback~\cite{kling_2015}. Consider a city or regional authority that puts a budget or planning decision to its residents, many of whom would rather delegate a specialised question, such as transport or water policy, to a neighbour they trust than study it themselves. The same model suits governance on a blockchain, such as a treasury vote in a large decentralised autonomous organisation (DAO), where participation is open and voter attention is scarce, and where public infrastructure for verifying the vote already exists. In both settings any party should be able to check the final tally from a succinct proof rather than trust an authority to compute it. Meeting that standard requires tallying transitive delegation correctly and verifiably across a population that may reach millions, on infrastructure that is itself Byzantine-fault-tolerant (BFT), and no system that we know of meets both requirements.

Existing approaches each provide part of what such a vote needs. On-chain self-tally LD constructions compute the transitive tally transparently, but they rely on the ledger's own transparency instead of a succinct cryptographic proof, so that checking the tally means re-executing it. Even the fastest brings the per-vote on-chain cost to $O(\log n)$ only by freezing delegations and precomputing $O(n)$ state off chain~\cite{fan_2019}. End-to-end-verifiable voting systems give strong public verifiability, but they do so for direct ballots, with neither delegation nor a BFT consensus core~\cite{adida_2008,clarkson_2008,cortier_2019,benaloh_2024}. Delegated-governance systems for DAOs do support delegation, but as single-hop proxy voting, and private-delegation designs such as Kite~\cite{nazirkhanova_2025} decrypt the final tally through a trusted authority (one key holder, or several under threshold decryption) holding the key to every encrypted delegation. A recent vision paper~\cite{hartnell_2025} observes that resolving transitive delegation is too expensive for a single on-chain transaction at DAO scale. It proposes moving this resolution off chain under an operator-attested, economically secured architecture, which it does not build, and it gives no succinct proof of the transitive tally.

Building LD into a BFT protocol also introduces a second, subtler hazard that is the source of much of the difficulty. The natural design instinct is to let delegation weight decide the consensus quorum, so that a delegate who has accumulated voting power also carries proportionate authority over which values commit. This reopens, inside consensus, the weight-concentration problem that critics of LD have long raised, because a coalition holding a large share of delegation weight but only a small share of validator seats can then subvert the quorum. We refer to this as the weight$\neq$count attack, and its governance-layer analogue, a handful of delegates holding enough delegated voting power to dictate outcomes, has been measured in deployed DAOs~\cite{delgado_2025}. A deployable design must therefore resolve a three-way trilemma under a Byzantine fault threshold of $f=\lfloor (n-1)/3\rfloor$, between security against weight concentration, scalability to large validator sets and voter populations, and efficiency of the consensus core. Only two of these trilemma legs, security and scalability, are among the three main results reported below. The third, efficiency, is reported as a secondary signature-aggregation result (\cref{sec:eval-efficiency}), and its place among the main results is taken by the verifiable liquid-democracy tally layer that is FlowNet's central novelty.

The adversary we design against is the one that classical BFT protocols assume, joined by the coalition that this hazard introduces (\cref{sec:model}). The network is partially synchronous, and a static Byzantine adversary corrupts up to $f$ validators, which may equivocate, withhold votes or client requests, replay or forge signatures, or stay silent (\cref{sec:model:threat}), while a coalition may also gather delegated weight far beyond its share of seats (\cref{sec:model:attack}). Against this adversary the first security goal of a protocol for such a vote is commit safety, under which no two honest validators commit conflicting values, and the second is a tally that anyone can check from a succinct proof without trusting a tallier. The third is a quorum in which a coalition's share of authorising power is no larger than its share of validator seats, whatever delegated weight it holds. We set out in \cref{sec:model:goals} where each goal is argued or measured and how far that evidence reaches, while liveness is expected only after stabilisation and has no theorem (\cref{sec:lim-liveness}).

The enabling technology has matured on the consensus and cryptographic sides independently. On the consensus side, modern leader-based BFT protocols have driven communication from the all-to-all $O(n^2)$ of classical Practical Byzantine Fault Tolerance (PBFT)~\cite{castro_2001} down towards $O(n)$ through linear leader aggregation~\cite{yin_2019,gelashvili_2021}, with tree-based dissemination and aggregation then spreading that load off the single leader~\cite{neiheiser_2021}. On the cryptographic side, silent-setup threshold-signature schemes now produce constant-size aggregate certificates over weighted, dynamically rotating committees~\cite{garg_2023,kate_2025}. Together, linear aggregation and constant-size weighted certificates are precisely the ingredients that a weighted, epoch-rotating BFT committee needs if it is to avoid paying for delegation with a quadratic communication cost. What has been missing is a single built system that composes a verifiable transitive-delegation tally over an $O(n)$ BFT core while keeping delegation weight from subverting the quorum.

In this paper we present FlowNet, a permissioned BFT consensus protocol carrying a verifiable, population-scale, transitive-delegation tally. We arrived at this design through a systematic evaluation campaign that asked whether LD and reputation primitives can carry authority inside BFT consensus, and the answer at the consensus layer is largely negative. Making delegation weight drive the quorum leaves it either decorative (computed but not consumed) or, once it is consumed, the source of the weight$\neq$count attack, and consuming it also degrades throughput sharply, with a $6.0\times$ collapse when a dominant-weight seat is silent (\cref{sec:eval-sec-dwc}). This finding motivated the two-layer approach that is FlowNet's central contribution, in which a state-of-the-art (SOTA) leader-based BFT core with the star message pattern of HotStuff commits the verifiable tally with each agreed block as application-layer data that is never read into the quorum. The core is conventional by design, so that the novelty lies in the layering and the tally. It is still a research implementation, and \cref{sec:design:star} sets out the commit rules on which its safety argument rests, while \cref{sec:lim-liveness} sets out the liveness limits that remain. FlowNet's tally is verifiable but not private, and we do not claim ballot privacy. We do measure where that scope ends, with a public-tally coercion-resistance envelope and a secret-ballot composition over the powers that the tally proof certifies (\cref{sec:eval-privacy,sec:lim-privacy}).

We benchmarked this architecture in a discrete-event simulator against honest reference implementations of four protocols, PBFT~\cite{castro_2001}, HotStuff~\cite{yin_2019}, Streamlet~\cite{chan_2020} and Tendermint~\cite{buchman_2018}, and established three main results. First, a leader-aggregation star with a succinct weighted certificate brings communication close to the $O(n)$ of modern leader-based BFT (\cref{sec:bg-bft}) in both messages and bits. We measured this with every validator honest, both with delegation weight counted in the quorum (\cref{sec:design:weighted}) and with the hard decouple armed, the configuration in which the quorum counts validators and never reads delegation weight. Its throughput keeps pace with a 30\,Hz offered load to $n{=}512$, at 27.1~transactions per second (tps) as measured and 29.33~tps per simulated second (\cref{sec:eval-simulator}). Its message count and total bits grow with log--log slopes of 1.015 and 1.016. At $n{=}512$ the succinct certificate gives a $27.7\times$ bandwidth saving, with the certificate modelled at the size of the published construction. Second, the hard architectural decouple, which we recommend for deployment, removes the weight$\neq$count attack by construction, because a coalition that gathers delegation weight but holds few validator seats cannot reach a quorum that counts validators. Without the hard decouple the attack-success fraction, which measures how much of the quorum's authorising power the coalition commands, is 0.909, and with it the fraction falls to the count bound 0.500, which is the coalition's share of the seats (\cref{sec:eval-sec-shares}). Third, the transitive-delegation tally is built and shown to work end to end, and the Nova folding prover of \cref{sec:bg-threshold} has produced a proof of its relation for one million voters. The tally's $O(n)\to O(\log n)$ per-update reduction gives a $47{,}619\times$ advantage in operation count at one million voters. Producing the million-voter proof took about 100 core-hours of one processor core and 1.10\,GiB of peak memory. Anyone can check its 11{,}789\,B proof against the published commitments in 1.02\,s with the verifier's parameters cached, or in about 20\,s in a fresh process (\cref{sec:eval-prover-scale}). Its elapsed time was 4.34~days on one pinned core of a shared host, and the result holds under the qualifications of \cref{sec:model:trust}, which include that its soundness at this depth rests on a heuristic and not on a theorem.

The novelty of FlowNet is the conjunction, in one built and benchmarked artefact~\cite{flownet_codebase}, of (i)~a verifiable transitive-delegation tally at population scale, (ii)~a BFT consensus core, (iii)~the weight$\neq$count hard decouple, which bounds a coalition's share of the quorum by its share of validator seats, and (iv)~$O(n)$ communication. Earlier work holds each of these properties, two of them in full and two only in part, but no single system holds all four (\cref{sec:related-work}). Our $O(n)$ measurements were made in simulation with the hard decouple off and with it armed, using stub cryptography, a modelled certificate size and honest leaders (\cref{sec:eval-msg}). The million-voter proof was likewise produced offline and its root was not committed by a consensus run, while the live chain carried tallies of up to about ten thousand ballots per cycle with the earlier prover and verifier (\cref{sec:eval-op-tally}). FlowNet's transferable lesson is empirical guidance on where delegation belongs in a verifiable governance stack, which is in a layer over consensus and not inside the quorum. The remainder of the paper takes each main result in turn, with the scalability mechanisms (\crefrange{sec:design:star}{sec:design:cert}) measured in \cref{sec:eval-scalability} and the hard decouple (\cref{sec:reframe:security}) measured in \cref{sec:eval-security}. The verifiable tally layer (\cref{sec:reframe:tally}) is evaluated in \cref{sec:eval-ld-layer}, and an operational deployment on a live four-node chain, built on the Substrate blockchain framework, additionally corroborates these building blocks (\cref{sec:eval-operational}). \Cref{sec:discussion,sec:limitations} then interpret these results and set out their limits.

\section{Background}
\label{sec:background}

FlowNet draws on three bodies of work that have, until now, advanced largely independently, namely BFT consensus, LD and end-to-end-verifiable voting. This section introduces the technical preliminaries from each of them, and the two cryptographic primitives of \cref{sec:bg-threshold}, that the design (\cref{sec:design}) and the two-layer approach (\cref{sec:reframe}) build upon.

\subsection{Byzantine-fault-tolerant consensus}
\label{sec:bg-bft}

A BFT consensus protocol lets a set of $n$ validators agree on a totally ordered log of values~\cite{castro_2001,yin_2019} while tolerating up to $f$ faulty participants, which may behave arbitrarily (``Byzantine'')~\cite{lamport_1982}. The classical bound for safety and liveness is $f < n/3$, and FlowNet inherits the standard optimal threshold of $f = \ensuremath{\lfloor (n-1)/3 \rfloor}$ (equivalently $n \ge 3f+1$). PBFT~\cite{castro_2001} established the leader-based design that later protocols refine, in which a designated leader proposes and the validators converge through two all-to-all voting rounds (prepare and commit). Each round is gated on a quorum certificate (QC) of at least $\lfloor 2n/3 \rfloor + 1$ matching votes, more than two thirds of the validators, that any party can check. Because every validator sends its vote to every other validator in both rounds, PBFT's two-round all-to-all pattern costs $O(n^2)$ messages per decision, and this cost became the dominant scalability concern for the line of work that followed.

The chained, leader-rotating descendants of PBFT progressively reduced this cost. HotStuff~\cite{yin_2019} replaced PBFT's all-to-all voting with rounds in which the leader collects the votes and combines them into a threshold-signature QC, which gives $O(n)$ authenticators per decision. By adding a third voting phase it kept this cost linear even across leader replacement (``linear view change''), and its chained variant pipelines consecutive proposals. Tendermint~\cite{buchman_2018} adapted a PBFT-like round structure to gossip-based communication among blockchain validators with weighted voting power, while Streamlet~\cite{chan_2020} distilled the family to a minimal ``textbook'' protocol. Later refinements, and some from the same period, tightened latency, robustness and dissemination topology. SBFT~\cite{golangueta_2018} began this line by linearising the common case of PBFT, an honest leader after the network has stabilised (which Fast-HotStuff and Jolteon call the happy path), with collectors and threshold signatures. Fast-HotStuff~\cite{jalalzai_2022} and Jolteon/Ditto~\cite{gelashvili_2021} then cut HotStuff's commit latency to two rounds and hardened it against forking attacks and asynchrony, and Kauri~\cite{neiheiser_2021} replaced the leader star with pipelined dissemination and aggregation trees. All of them keep the common case linear, although the view changes of Fast-HotStuff and Jolteon and the asynchronous fallback of Ditto are quadratic. The earlier Zyzzyva~\cite{kotla_2007} (speculative execution) and Algorand~\cite{gilad_2017} (gossip-based committees selected by a verifiable random function) attacked latency and scale from orthogonal directions.

We treat this leader-based, QC-driven, $O(n)$-message family as the state of the art against which a modern core should be measured. FlowNet's core belongs to this class (a leader-aggregation star, \cref{sec:design}), and PBFT, HotStuff, Streamlet and Tendermint serve as the honest reference baselines in the evaluation (\cref{sec:evaluation}). A parallel and more recent line decouples data dissemination from ordering by using a directed acyclic graph (DAG-BFT~\cite{danezis_2021,spiegelman_2022,babel_2023,shrestha_2024,arun_2024,jovanovic_2024,polyanskii_2025,polyanskii_2026,zhang_2025}). FlowNet is leader-based rather than a DAG, but the DAG line is relevant background for the communication-cost framing of FlowNet's certificate layer (\cref{sec:rw-clusters}).

\subsection{Liquid democracy and transitive delegation}
\label{sec:bg-ld}

Liquid democracy is a voting model that interpolates between direct and representative democracy, in which a voter may vote directly or pass their vote to a delegate, who may pass it on again. A single ballot can therefore carry the transitively accumulated weight of an entire reachable sub-graph of delegators~\cite{blum_2016}, and this transitive accumulation is both the model's appeal and its central difficulty. Resolving a voter's effective voting power is a graph computation that requires traversing multi-hop delegation chains, detecting and resolving cycles (a delegates to b, b back to a) and then aggregating weight across the reachable sub-graph for every voter.

The theory literature characterises when this model is desirable. Kahng, Mackenzie and Procaccia~\cite{kahng_2018} give an algorithmic account of decision quality in which they prove that no local delegation mechanism can guarantee that liquid democracy outperforms direct voting, while a non-local one can. Noel, Suzuki and Vetta~\cite{noel_2021} establish bicriteria approximation and price-of-stability guarantees for the induced delegation game. These results motivate runtime mechanisms that bound delegation-weight concentration, a concern that recent measurement work on voting-power concentration in DAOs~\cite{delgado_2025} has quantified for deployed token-governance systems.

The closest algorithmic ancestor of FlowNet's tally engine is Fan et al.~\cite{fan_2019}, who give a fast, $O(\log n)$-per-update self-tally algorithm for transitive (multi-level) delegation and realise it as an on-chain segment/interval tree on Ethereum, an approach that FlowNet's tally adapts (\cref{sec:tally:structure}). Fan et al.\ report that naive tallies, which traverse the delegation graph on chain, hit Ethereum's gas limit below about $1{,}000$ voters, the wall their own algorithm removes. Their self-tally nevertheless remains transparent rather than succinct, being checkable only because every ballot and delegation is in the clear on chain, and its million-voter deployability is claimed but not measured.

\subsection{Verifiable voting and the meaning of \texorpdfstring{``verifiable''}{"verifiable"}}
\label{sec:bg-verifiable}

End-to-end-verifiable (E2E-V) election systems let any observer check that ballots were correctly recorded and tallied without trusting the election infrastructure. Helios~\cite{adida_2008}, Belenios~\cite{cortier_2019} and ElectionGuard~\cite{benaloh_2024} are the canonical deployed exemplars and Civitas~\cite{clarkson_2008} the canonical coercion-resistant research prototype, and the systematisation-of-knowledge of Cortier et al.~\cite{cortier_2016} distils the family's verifiability notions into a single formal Küsters--Truderung--Vogt (KTV) framework that is the definitional reference for what ``verifiable'' means. We adopt the vocabulary of that framework, in which a verifiable election is characterised by a \emph{result function} $\rho$ over the recorded ballots together with proofs that the published outcome equals $\rho$ applied to those ballots. In every system of this cluster the result function $\rho$ is a flat homomorphic sum or mixnet count, and the corresponding verification cost is linear in the number of ballots, because the verifier reads an $O(n)$ record. FlowNet's contribution, developed in \cref{sec:reframe}, is to instantiate $\rho$ as an aggregation over transitive delegation instead of a flat count, and to prove it succinctly.

Ballot secrecy and coercion-resistance, the axis optimised by Civitas and by more recent anonymous-voting work~\cite{jeong_2024,dziembowski_2025}, are orthogonal to FlowNet's verifiability claim and are not claimed in this paper (\cref{sec:lim-privacy}).

\subsection{Threshold signatures, succinct certificates and folding proofs}
\label{sec:bg-threshold}

Two cryptographic primitives keep FlowNet's costs from growing with scale, one for the certificates of the consensus core and one for the proof of the tally. The first is a \emph{weighted threshold signature}, a constant-size certificate attesting that signers who hold more than a threshold of the total weight signed a message. Among such schemes, hinTS~\cite{garg_2023} introduced threshold signatures with a silent setup and native weighted thresholds, and Dyna-hinTS~\cite{kate_2025} extended it to per-epoch dynamic committees drawn from a fixed signer set while keeping weighted support. Its committee-security argument assumes that a randomness beacon selects each committee, and so a committee chosen in any other way relies instead on the hinTS-style bound of fewer than a threshold of corrupt signers within the committee. These schemes build on Kate--Zaverucha--Goldberg (KZG) polynomial commitments~\cite{kate_2010} and the compact-multisignature line~\cite{boneh_2018}, while neighbouring lines built on distributed key generation support runtime weight and threshold changes~\cite{choi_2026} and weighted, reconfigurable threshold Elliptic Curve Digital Signature Algorithm (ECDSA) and Schnorr signing over asynchronous networks~\cite{friedman_2025}. FlowNet implements its own succinct weighted certificate over BLS12-381 and KZG (\cref{sec:design:cert}).

The second primitive is a succinct proof of the tally relation itself. Because an input of up to a million voters exceeds what a single-shot zero-knowledge succinct non-interactive argument of knowledge (zk-SNARK) circuit can hold in memory, FlowNet's tally prover obtains this proof through incrementally verifiable computation (IVC), using Nova folding~\cite{kothapalli_2022} to prove a long computation one step at a time. The prover runs Nova over a cycle of two elliptic curves~\cite{nguyen_2023}, and each step folds four voters into a running instance whose size is independent of the number of steps. At the end the prover compresses the fold into one succinct proof that a verifier checks against the published statement (\cref{sec:reframe}).

\section{Related work}
\label{sec:related-work}

FlowNet's contribution is a conjunction of four properties realised in one built and benchmarked system. These are (1) a verifiable, transitive-delegation tally at population scale; (2) a BFT consensus core; (3) a structural decoupling of delegation weight from the consensus quorum (the weight$\neq$count hard decouple); and (4) $O(n)$ communication in both messages and bits. This section shows which of these properties each earlier work holds and that no single prior work holds all four. It acknowledges what each peer does before marking out the complementary niche, and it begins with the closest peer.

\subsection{Closest prior work: Kite, cited and distinguished}
\label{sec:rw-kite}

The closest prior work to FlowNet's verifiable liquid-democracy tally layer is Kite~\cite{nazirkhanova_2025}, which provides private delegation of voting power for DAO governance. In Kite a member can delegate, re-delegate and revoke voting power without revealing who they delegated to, so that not even the delegate learns the delegator's identity. Kite is built on Ethereum as a Solidity extension of Compound's Governor Bravo, with an OpenZeppelin ERC-20 (Ethereum fungible-token standard) voting token, proves correctness with zero-knowledge SNARKs and analyses security in the universal-composability framework. The comparison is essential because Kite and FlowNet share cryptographically handled delegation, revocation and a finalised on-chain substrate. They differ in four respects, set out below, which bear on the first three of FlowNet's four properties.

The first difference is that Kite is single-hop proxy voting while FlowNet is transitive. By its own framing, in Kite ``each voter can only delegate their own voting power, they cannot delegate someone else's,'' a design that ``ensures there are never delegation cycles,'' which Kite states is what distinguishes it from liquid-democracy systems. Kite therefore sidesteps the transitive-tally and cycle-resolution problem by construction, while FlowNet takes on that problem by implementing the full transitive liquid-democracy tally, which resolves cycles by abstention (\cref{sec:tally:cycles}) and keeps the cost of each update at $O(\log n)$.

The second difference lies in who must be trusted for the result. Kite's final tally is decrypted by an authority holding the decryption key for all encrypted delegations. Its implementation posts a zero-knowledge proof of correct decryption, so that the published result can be checked, but the authority stays trusted for confidentiality and for its availability to decrypt, whether or not threshold decryption spreads its key across several holders. Kite also proves each delegation and vote operation separately over a single-hop tally, whereas FlowNet's public tally needs no key-holding authority, because it hides nothing and its published result is a succinct proof of the transitive-tally relation itself that anyone can check against the published commitments. Once ballots are encrypted (\cref{sec:tally:secret}), FlowNet relies on threshold trustees for decryption, as Kite does.

The third difference is that Kite has no BFT consensus core, since it runs as an on-chain smart contract atop an assumed ledger (Ethereum as bulletin board). FlowNet is itself a BFT consensus protocol, and we benchmarked its consensus core, built on the leader-aggregation star, against four honest reference protocols (\cref{sec:evaluation}).

The fourth difference lies in what each system optimises. Kite's axis is delegation privacy, and its voting power is token-weighted (an ERC-20 balance) with no weight$\neq$count concern, whereas FlowNet's axes are the verifiability of the transitive tally and the weight$\neq$count hard decouple. Kite hides who a member delegated to, while FlowNet proves that the tally is correct, transitive and cycle-resolved and that delegation weight cannot subvert the BFT quorum.

Delegation and ballot privacy are Kite's axis, not FlowNet's (\cref{sec:lim-privacy}). Privacy has two halves, who delegates to whom and what each ballot says, and the ballot-content half composes as a homomorphic weighted aggregation over the public powers that the tally proof certifies (\cref{sec:tally:secret}), while the public tally's coercion-resistance leakage is a measured envelope (\cref{sec:lim-privacy}). What remains open on the privacy axis is therefore delegation privacy in Kite's sense and receipt-freeness, under which a voter cannot prove to anyone how they voted, not the secret-ballot composition itself.

\subsection{Verifiable off-chain governance: an architecture without a construction}
\label{sec:rw-hartnell}

In independent, concurrent work, Hartnell and Battaglia~\cite{hartnell_2025} propose a framework for verifiable off-chain governance that combines trusted execution, verifiable services and zero-knowledge proofs, and they place the transitive tally beyond on-chain computation. Computing effective voting power, they observe, ``requires resolving multi-hop delegations, detecting cycles, and aggregating weights across the reachable subgraph for each voter or proposal,'' and ``[a]t DAO scale, this traversal does not fit within a safe transaction.'' They propose an operator-attested off-chain resolution, in which bonded operators agree on the resolved weights and post a Merkle root of them, verified economically and not by a succinct proof, and their work provides architectural specifications and security models rather than a built and benchmarked construction. We therefore position it not as a baseline but as an independent confirmation that the on-chain gap is real, and FlowNet supplies a built and measured transitive tally with a succinct proof.

\subsection{The supporting clusters}
\label{sec:rw-clusters}

The remaining prior work falls into four clusters from which FlowNet inherits standards or building blocks. The E2E-V voting cluster is the verifiability ancestry that FlowNet descends from, and it comprises Helios~\cite{adida_2008}, Civitas~\cite{clarkson_2008}, Belenios~\cite{cortier_2019}, ElectionGuard~\cite{benaloh_2024}, the systematisation-of-knowledge of Cortier et al.~\cite{cortier_2016} and recent anonymous-voting work~\cite{jeong_2024,dziembowski_2025}. These systems tally direct ballots with a flat count, the exception being Burn Your Vote~\cite{dziembowski_2025}, which adds single-hop delegation to a trusted representative and token-weighted tallies, still without a verifiable transitive tally. Minimal Anti-Collusion Infrastructure (MACI)~\cite{maci}, a SNARK-verified tally of direct ballots under a trusted coordinator, sits beside them. FlowNet inherits their verifiability standard and widens the result function from direct ballots to transitive delegation (\cref{sec:bg-verifiable}).

The liquid-democracy theory cluster~\cite{blum_2016,kahng_2018,noel_2021} analyses the model's desirable properties without building a system, and FlowNet turns several of these properties into runtime mechanisms, with Kahng et al.'s decision-quality concern becoming a delegation-weight cap and the DAO voting-power-concentration problem~\cite{delgado_2025} the weight$\neq$count hard decouple. In security terms the weight$\neq$count attack is a capture of the quorum by an adversary that cannot corrupt a third of the validators and so gathers delegated weight instead (\cref{sec:model:attack}). The hard decouple answers it at the consensus layer, by holding the coalition's share of the quorum to its share of seats. FlowNet also builds on the accountability line for BFT consensus, which provably identifies the validators that equivocated~\cite{civit_2021,sheng_2021}, and propagates the resulting penalties along the delegation graph (\cref{sec:reframe:security}). FlowNet's tally descends most directly from Fan et al.~\cite{fan_2019}, whose Merkle-plus-interval-tree approach to $O(\log n)$ transitive self-tally it builds on, adding a succinct proof of the tally, a BFT consensus core and the weight$\neq$count hard decouple.

The scalable-BFT cluster defines the frontier against which FlowNet's conventional core is positioned. The leader-based line of HotStuff and Jolteon~\cite{yin_2019,gelashvili_2021,jalalzai_2022} reaches $O(n)$ messages per decision in the common case through the leader star, and HotStuff and Jolteon, whose certificates are each a single threshold signature, reach $O(n)$ bits as well~\cite{yin_2019,gelashvili_2021}. Kauri~\cite{neiheiser_2021} spreads the star's load across trees and aggregates votes into Boneh--Lynn--Shacham (BLS) multisignatures, whose size grows with the committee because they identify their signers with a bit vector~\cite{kate_2025}. The DAG-BFT line~\cite{danezis_2021,spiegelman_2022,babel_2023,shrestha_2024,arun_2024,jovanovic_2024,polyanskii_2025,polyanskii_2026,zhang_2025} trades message complexity for throughput, with $O(n^2)$ messages and up to $O(n^3)$ metadata bits per round in dense DAGs~\cite{babel_2023,shrestha_2024,polyanskii_2026}. FlowNet's core adopts the HotStuff-style star and reaches the same $O(n)$ message count (\cref{sec:eval-scalability}). The threshold-signature cluster (hinTS~\cite{garg_2023}, Dyna-hinTS~\cite{kate_2025}, KZG~\cite{kate_2010} and compact multisignatures~\cite{boneh_2018}) supplies building blocks that FlowNet consumes but specifies no consensus protocol of its own, and hinTS and Dyna-hinTS together give the weighted-signature, dynamic-committee, silent-setup combination that a weighted epoch-rotating committee needs. FlowNet implements its own certificate on this construction, with the full Dyna-hinTS soundness argument (\cref{sec:design:cert}), and it is this succinct certificate that brings the certificate-carrying broadcast down to $O(n)$ bits (\cref{sec:eval-scalability}).

\subsection{The four-way conjunction}
\label{sec:rw-conjunction}

\Cref{tab:novelty} summarises the positioning, and a work appears in it only if it holds at least one of the four properties in full or in part, which is why the liquid-democracy theory line and the analysis of DAO voting-power concentration are discussed above but not tabulated. A partial form (``$\sim$'') is a verifiable tally without transitive delegation or population scale in column (1) and one half of the hard decouple in column (3), and in columns (1) to (3) it can also be a design specified but not built. Column (4) counts both messages and bits, and its partial form is an $O(n)$ message count whose certificates grow with the committee or a constant-size certificate without a protocol. A property does not apply (``n/a'') in column (3) when a work has no quorum and no delegation weight, and in column (4) when it has no message-passing protocol of its own.

\begin{table}[t]
  \centering
  \caption{Comparison of prior work against the four FlowNet properties.
  ``$\checkmark$'' denotes that a property is held in full, ``$\sim$'' that it is
  held in part, ``$\times$'' that it is absent and ``n/a'' that it does not apply.
  A work is listed if it holds at least one property in full or in part.
  }
  \label{tab:novelty}
  \small
  \setlength{\tabcolsep}{4pt}
  \begin{tabular}{@{}lcccc@{}}
    \toprule
    Work & (1) Verifiable & (2) BFT & (3) Weight$\neq$count & (4) $O(n)$ \\
               & transitive tally & consensus core & hard decouple & communication \\
    \midrule
    Kite~\cite{nazirkhanova_2025}                 & $\sim$   & $\times$ & $\sim$   & n/a \\
    Hartnell and Battaglia~\cite{hartnell_2025}   & $\sim$   & $\sim$   & $\sim$   & n/a \\
    E2E-V, MACI~\cite{adida_2008,clarkson_2008,cortier_2019,benaloh_2024,maci} & $\sim$ & $\times$ & n/a & n/a \\
    Fan et al.~\cite{fan_2019}                    & $\sim$   & $\times$ & $\sim$   & n/a \\
    hinTS, Dyna-hinTS~\cite{garg_2023,kate_2025}  & $\times$ & $\times$ & n/a      & $\sim$ \\
    \midrule
    HotStuff, Jolteon~\cite{yin_2019,gelashvili_2021} & $\times$ & $\checkmark$ & $\sim$ & $\checkmark$ \\
    Kauri~\cite{neiheiser_2021}                   & $\times$ & $\checkmark$ & $\sim$ & $\sim$ \\
    DAG-BFT~\cite{danezis_2021,spiegelman_2022,babel_2023} & $\times$ & $\checkmark$ & $\sim$ & $\times$ \\
    \midrule
    \textbf{FlowNet}                              & $\checkmark$ & $\checkmark$ & $\checkmark$ & $\checkmark$ \\
    \bottomrule
  \end{tabular}
\end{table}

Every column has an earlier holder, the BFT core and $O(n)$ communication in full and the other two only in part. The scalable-BFT line holds a BFT consensus core, and HotStuff and Jolteon also hold $O(n)$ communication in messages and bits, while Kauri's multisignature certificate grows with the committee and the DAG line gives up the linear message count for throughput. The verifiable transitive tally is held at small scale by Fan et al., whose on-chain self-tally resolves multi-hop delegation and can be re-executed by anyone but was measured only on delegate chains of a few thousand voters on a local test chain. Kite, the E2E-V systems and MACI hold verifiable tallies of single-hop delegation or of direct ballots, and Hartnell and Battaglia specify a transitive resolution without building it. Earlier work holds the two halves of the hard decouple only separately, and the $\sim$ in column (3) marks either half. Every BFT protocol in the table counts validators in its quorum but has no delegation weight to keep out of it, while Kite and Fan et al.\ keep delegated voting power in a contract above a ledger whose agreement it never enters but have no quorum of their own. Hartnell and Battaglia come closest to holding three columns together, with a transitive resolution agreed by a count of bonded operators, but that agreement is an unbuilt attestation threshold verified economically, not a BFT consensus core. Dyna-hinTS, which extends hinTS to dynamic committees, supplies the constant-size weighted certificate that brings FlowNet to $O(n)$ bits on a weighted quorum, but as a signature scheme it runs no protocol whose communication could be counted.

The cross-column conjunction, a verifiable transitive-delegation tally over a BFT consensus core that structurally decouples weight from count, all at $O(n)$ communication, is held by no single prior work, although FlowNet itself shows the tally at population scale only in an offline proof whose root no consensus run committed (\cref{sec:introduction}). Composing earlier work comes close. A tally contract in the style of Fan et al.\ on a HotStuff-class chain would hold the BFT core, $O(n)$ communication and both halves of the hard decouple, but not the first property in full, a succinct proof of the transitive tally at population scale. That property is where the technical content lies (\cref{sec:tally:proof}), and the other three set the system it has to fit.

Dropping any one conjunct collapses FlowNet onto existing work. Without the verifiable transitive tally FlowNet is a conventional BFT chain with bolt-on governance. Removing the BFT core leaves the tally with no consensus layer of its own to commit it and certify its commitment, which is the position of the Fan et al.\ on-chain self-tally and of Kite, since both rely on an external ledger. Without the weight$\neq$count hard decouple FlowNet reintroduces the weight-concentration attack that a quorum counting delegation weight exhibits, and without $O(n)$ communication it is the all-to-all $O(n^2)$ liquid-democracy variant that does not scale. What is new is the first property in full, together with the combination of all four in one system that is built and benchmarked end to end.

\section{System and threat model}
\label{sec:model}

FlowNet targets a two-tier deployment, in which a small permissioned validator set runs BFT consensus and a large voter population participates through LD by casting or transitively delegating ballots. The model separates the two tiers because they differ in scale and in trust assumptions and, as the rest of this paper argues, should be coupled only through certified data, never through the consensus quorum itself.

\subsection{Network and timing model}
\label{sec:model:network}

We assume partial synchrony in the sense of Dwork, Lynch and Stockmeyer~\cite{dwork_1988}, in which a known bound $\Delta$ on message delay holds after an unknown global stabilisation time, while before that time messages may be delayed arbitrarily or lost. This is the standard timing assumption of the leader-based BFT family from which FlowNet's consensus core descends (PBFT~\cite{castro_2001}, HotStuff~\cite{yin_2019} and Tendermint~\cite{buchman_2018}), and FlowNet adopts it. Liveness is expected only after stabilisation, when an honest leader can drive a decision, and \cref{sec:lim-liveness} reports where the implementation falls short of it. The commit rule, with the single vote per slot and the verified commit certificate on which its safety argument rests, is in \cref{sec:design:star}, and what the core's lack of a lock costs is in \cref{sec:lim-core}. Our measurements come from a discrete-event simulator (\cref{sec:eval-methodology}) that models per-connection latency, message drops and reordering at the network layer instead of assuming an idealised synchronous broadcast.

\subsection{Validator and voter model}
\label{sec:model:participants}

The consensus core runs over a permissioned validator set of size $n$, meaning a fixed and known membership admitted by an operator, as opposed to an open (permissionless) set that anyone may join. Each validator holds one seat, and we write seat where the count of positions matters. Each validator also carries a reputation, a score between 0 and 1 that the protocol computes from the validator's recorded voting behaviour, in which a detected equivocation lowers the score and older behaviour counts for less than recent behaviour, and that the experiments seed per seat where stated. The deployment frame we evaluate is 10 to 100 validators, the operating range in which a leader-based BFT protocol is practical, and our scalability measurements extend this range to $n{=}512$. Layered above the validators is the voter population, whose target scale is $10^6$ voters, and each voter either votes directly or delegates their ballot to another participant. We assume that voters are admitted by an enrolment outside the protocol, so that each person holds one voter identity (\cref{sec:eval-op-ballot}). Delegations compose transitively, and a chain of delegations routes a voter's weight to the participant who ultimately votes on their behalf. We size the layer for delegation rates of up to $200{,}000$ acceptances ($\approx 20\%$ of the population) within a single voting window.

\subsection{The delegation (liquid-democracy) model}
\label{sec:model:delegation}

Each voter may keep their ballot or delegate it, and a delegate may pass it on in turn, so that the transitive closure of these delegations forms a directed graph over the population, in which we refer to a voter who retains their ballot as a \emph{sink}. The weight a sink commands is the sink's own intrinsic ballot plus the weight routed to it along incoming delegation chains. A sink is a voter and need not be a validator, and the tally publishes one resolved weight for each sink. In the consensus experiments the simulated delegations run between validators, so that a validator's consensus weight is its own vote plus the delegated weight it receives and any weight that the experiment seeds for it.

Two structural features of this graph shape the design choices in \cref{sec:design,sec:reframe}. First, the graph may contain cycles (mutual or longer-loop delegations), which a naive transitive tally cannot resolve, and FlowNet resolves them by abstention-on-cycle. Under this rule a voter inside a non-trivial strongly connected component (SCC), meaning a component of size greater than one or a self-loop, keeps their own intrinsic ballot, but the cycle does not diffuse weight outward and so abstains as a collective. The rule is realised by SCC condensation, detailed in \cref{sec:tally:cycles}. Second, the same graph serves another purpose as the accountability graph along which misbehaviour penalties propagate (\cref{sec:reframe:security}). Throughout FlowNet the delegation graph is treated as application-layer data and an accountability structure, and by default never as a source of consensus voting power.

\subsection{Threat model and the Byzantine adversary}
\label{sec:model:threat}

We assume a Byzantine adversary that may corrupt up to $f = \lfloor (n-1)/3 \rfloor$ validators, the classical optimal BFT bound (equivalently $n \ge 3f+1$), which is necessary even with signatures under partial synchrony~\cite{castro_2001,dwork_1988}. Corrupted validators may deviate arbitrarily, and in particular they may equivocate (sign conflicting messages for the same slot), withhold votes or client requests, replay or forge signatures, vote inconsistently or remain silent. To keep the comparison honest, our evaluation drives one uniform adversary envelope, whose ten strategies used in the cited runs are applied identically to FlowNet and to the four reference protocols. They are the random, silent, double-voting, equivocation, prepare-equivocation, withholding, weight-inflation, forged-signature, replay and delegation-forgery strategies. The adversary is static, in that its seats are fixed before a run, and each strategy is a fixed behaviour of those seats that neither adapts to the messages it observes nor controls the network's schedule. In prepare-equivocation a Byzantine leader sends every validator two versions of one proposal, under the same identifier but with different contents, in FlowNet's PREPARE (proposal) phase, which any validator can prove from the two signed versions, so that the leader is convicted and skipped when leaders are chosen. The strategy has no effect on the reference protocols. The security results of \cref{sec:eval-security} exercise a subset of the envelope, namely the high-weight/low-count coalition with a silent dominant seat and the prepare-equivocation strategy. Most of the security runs cited in \cref{sec:eval-security} were also repeated under an eleventh, opt-in strategy, a well-formed equivocation in which a Byzantine leader's conflicting proposals carry distinct identifiers and pass validation, and which the reference protocols treat as the envelope's equivocation strategy (\cref{sec:eval-safety-check}). Safety, meaning that no two honest validators commit conflicting values, must hold against any such adversary within the threshold.

\subsection{The weight\texorpdfstring{$\neq$}{!=}count attack}
\label{sec:model:attack}

Beyond the classical fault model, the LD setting introduces a distinct adversary, which this paper takes as its central security concern. If delegation weight were allowed to enter the consensus quorum, a coalition could accumulate large delegated weight while controlling only a small number of validators, and so wield decision power out of proportion to its count. We call it the weight$\neq$count attack, because the gap between a coalition's delegation weight and its validator count becomes an attack surface. We measure it by the attack-success fraction, defined as the part of the quorum's authorising power that the coalition holds. The simulator reads this share once, from the per-validator weight map that the engine installs at the start of a run, which makes it a static share of power and not an observed rate of successful attacks. In the configuration behind the security results, consensus weight and reputation are set independently, so that one seat may hold high weight and low reputation at once. With no mitigation the fraction then sits far above the count bound, which is the coalition's share of seats and the most that a count quorum can give it. The hard architectural decouple of \cref{sec:reframe:security} brings the fraction down to the count bound by construction, and \cref{sec:eval-sec-shares} reports the measured shares and the safety record of each configuration.

\subsection{Trust assumptions}
\label{sec:model:trust}

FlowNet's cryptographic trust rests on three components, namely BLS signatures~\cite{boneh_2004} over BLS12-381~\cite{garg_2023} with plain aggregation, a KZG polynomial commitment~\cite{kate_2010} in the succinct weighted certificate (\cref{sec:design:cert}) and a folding proof with a transparent setup for the tally. In plain aggregation every validator's public key is known to all and an aggregate verifies against the signers' keys, and in the plain public-key model this resists rogue-key forgery only with proofs of possession or the key-aggregation coefficients of Boneh, Drijvers and Neven~\cite{boneh_2018}. In the simulator each key is derived from its node identity, which an adversary cannot choose, while a production deployment takes rogue-key protection from its key registration, outside this model. The certificate's KZG commitment uses a powers-of-tau structured reference string, which needs a trusted setup that our artefact stands in for with a fixed seed (\cref{sec:design:cert}). The certificate is instantiated through the hinTS weighted-threshold construction~\cite{garg_2023}, whose security is proven in the algebraic group model, and its Dyna-hinTS refinement~\cite{kate_2025}, whose committee-security argument assumes beacon-random committee selection and a random oracle (\cref{sec:bg-threshold}). The proof carried by the verifiable liquid-democracy tally layer is a succinct argument from an IVC folding scheme whose transparent setup needs no per-instance trusted ceremony (\cref{sec:tally:proof}). Its knowledge soundness is proven for a constant number of folding steps~\cite{kothapalli_2022}, and step-by-step extraction reaches only $O(\log\lambda)$ steps in the security parameter $\lambda$~\cite[Remark~2]{nguyen_2023}. At the 262{,}144 steps of the million-voter proof its soundness therefore rests on a heuristic and not on a theorem, namely the standard one for deep recursion that no attack on recursion of arbitrary depth is known~\cite{kothapalli_2022}, as for every Nova deployment. Like the certificate's reference string, the secret blinders that hide what the tally's commitments commit to have a stand-in in our artefact, which derives them from a public formula of the population size and topic. In the artefact and in the million-voter run the commitments therefore hide nothing, and a deployment must draw its blinders at random and at full width.

Five qualifications bound what the model does and does not establish. First, the $f < n/3$ guarantee is by validator count on FlowNet's recommended (hard-decoupled) configuration, and by delegation weight on the optional weighted-quorum configuration, which is the comparison baseline for the security results. The star's communication slopes of \cref{sec:eval-scalability} were measured on both configurations, with the hard decouple off and armed. On the weighted configuration the safety argument also needs every validator to hold the same weight table and the Byzantine seats to hold under one third of the weight, and the protocol enforces neither. With weight snapshots refreshed each epoch, a commit certificate must also clear the count quorum, on which safety there rests (\cref{sec:design:weighted}). Second, our measurements come from a simulator and not a wide-area deployment, a threat to validity that the Limitations (\cref{sec:lim-sim}) take up. Third, on the weighted path the succinct weighted certificate of the consensus core assumes a signing committee whose Byzantine members together hold under one third of its weight, while anyone can check the tally layer's proof of correct tabulation against the published commitments, with no trusted tallier (\cref{sec:tally:proof}). Fourth, the optional secret-ballot composition (\cref{sec:eval-op-ballot}) adds assumptions that the public tally does not need. Ballot secrecy holds only while fewer than $t$ of the $m$ trustees collude, and the coercion-resistance mechanics inherit the assumptions of Juels, Catalano and Jakobsson~\cite{juels_2005}, which are an honest registrar, a registration step that the coercer cannot observe and an anonymous channel for casting. The live-chain runs of this composition assume all three of these conditions and build none of them. Fifth, an accepted tally proof shows that the prover knows a population satisfying $R_\mathit{tally}$ for the published commitments, but not who chose that population or that it is the enrolled electorate, which a deployment must attest separately. The proof also rests on a pinned folding library that we have not audited and on a composition of the compressed proof that we argue but that no published theorem covers, and these two items travel with the million-voter result together with its heuristic soundness (\cref{sec:lim-binding}).

\subsection{Security goals}
\label{sec:model:goals}

FlowNet's security goals follow from this model, and we state each of them here with where it is argued or measured and how far that evidence reaches. The first is commit safety, under which no two honest validators commit different proposals at one slot. \Cref{sec:design:star} states it as a property with its assumptions, argues it by quorum intersection for every $n$ and confirms it by model checking and a handler replay at four validators. The second is tally integrity, under which an accepted proof shows that the delegations, weights and cycle resolution of a population the prover knows satisfy $R_\mathit{tally}$ for the published commitments (\cref{sec:tally:proof}). At the million-voter depth its soundness rests on the heuristic set out above, and it says nothing about who chose the population. The third is public verifiability, so that anyone who holds the published commitments can check the tally proof without the voter data, the prover or a trusted tallier. The fourth is the separation of weight from count, under which a coalition's share of the quorum's authorising power is at most its share of validator seats, which the hard decouple of \cref{sec:reframe:security} gives by construction and \cref{sec:eval-sec-shares} measures. Liveness after stabilisation is a goal of the design but not a claim of this paper, because the code has no liveness theorem (\cref{sec:lim-liveness}), and ballot and delegation privacy are not goals of the public tally (\cref{sec:lim-privacy}).

\section{Design: the consensus core}
\label{sec:design}

With the adversary and the weight$\neq$count concern fixed (\cref{sec:model:threat,sec:model:attack}), what remains is a consensus core that must carry the verifiable tally without paying for delegation inside the quorum. FlowNet's consensus core is, by design, a conventional SOTA leader-based BFT protocol with the star message pattern of HotStuff~\cite{yin_2019} and Jolteon~\cite{gelashvili_2021}. Reputation enters FlowNet's recommended configuration only as accountability state, in which penalties for detected equivocation propagate along the delegation graph (\cref{sec:reframe:security}), and through an opt-in minimum-reputation gate on delegation certificates, the signed records by which a participant delegates. It does not weight the quorum, and the leader in our consensus and security results is not chosen by reputation either, because the reputation-weighted leader samplers are opt-in and were switched on only for the reconciliation runs of \cref{sec:eval-op-reconcile} and on the live chain (\cref{sec:eval-op-consensus}). The core's job is to carry the tally layer that holds FlowNet's central novelty (\cref{sec:reframe:tally}) at a scalable and well-understood operating point, which is why its conventionality is a deliberate choice. This section describes the core's mechanisms in the order of the scaling path that the evaluation follows. Every one of them is opt-in and off by default, and when it is off the protocol runs exactly as the baseline, so that the default configuration reproduces standard count-quorum BFT and each optimisation can be measured in isolation.

\subsection{Phases, leadership and the baseline configuration}
\label{sec:design:phases}

The core proceeds in epochs, each driven by a leader that proposes a value in a PREPARE message and collects a two-round PREVOTE/PRECOMMIT quorum, while a pacemaker rotates the leader and triggers a view change on timeout. To attribute every measured effect to the mechanism that produced it, the evaluation needs a default configuration that is exactly the pre-optimisation protocol, in which each validator contributes one vote and the quorum is the standard $\lfloor 2n/3 \rfloor + 1$ count threshold. FlowNet provides this default by gating the per-validator consensus-weight machinery described below entirely behind a single configuration flag. When that flag is off, the receiver clamps every incoming vote weight to $1.0$, which recovers one-vote-per-validator counting, and we use this baseline throughout the evaluation.

\subsection{The delegation-weighted quorum layer}
\label{sec:design:weighted}

Delegation-weighted consensus, the opt-in layer in which the quorum counts delegation weight, is described first, as a contrast baseline and not a contribution, because it is the substrate on which the weight$\neq$count attack lives and the configuration that the hard architectural decouple of \cref{sec:reframe:security} retires. When this layer is enabled, the engine builds a per-validator consensus-weight map. Each validator's weight is $1.0$ (its intrinsic ballot) plus the aggregated delegation weight routed to it from the delegation graph frozen for the voting window and an optional seeded gradient (a per-seat weight profile fixed by the experiment), floor-clamped. A decision then requires a weighted two-thirds quorum, with threshold $(W \cdot 2/3) + \varepsilon$ over the total weight $W$. This quorum is BFT-sound by the same intersection argument as the count quorum, because any two quorums that each carry more than $2W/3$ weight intersect in more than $W/3$, and so two conflicting decisions cannot both gather a quorum certificate. The argument holds provided every validator holds the same weight table and the Byzantine seats hold under one third of the weight, neither of which the protocol enforces. Under the weight snapshots that refresh from epoch to epoch (\cref{sec:design:snapshot}) the seats are not shown to hold one table, and so a commit certificate there must also clear the count quorum, on which safety in those modes rests.

\subsection{The leader-aggregation star: \texorpdfstring{$O(n)$}{O(n)} communication}
\label{sec:design:star}

The main scalability mechanism turns FlowNet from an all-to-all $O(n^2)$ outlier into a protocol with $O(n)$ communication, which requires that votes no longer travel from every validator to every other. In the leader-aggregation star, followers route their PREVOTE/PRECOMMIT votes only to the leader of the current epoch, which aggregates them into a single QC, as in the linear-communication pattern of HotStuff~\cite{yin_2019}. Unlike HotStuff, which commits only after a chain of three such QCs (prepare, pre-commit and commit), FlowNet's leader commits directly off the resulting verified two-thirds PREVOTE aggregate QC, and so no second all-to-all PRECOMMIT round is needed. That QC counts delegation weight on the weighted-quorum path and validators under the hard decouple (\cref{sec:reframe:security}). The leader then broadcasts the committed result once to all $n$ validators, and each follower finalises off that result once the commit certificate it carries verifies. Committing off one QC removes the round in which HotStuff locks a value before it commits it, and \cref{sec:lim-core} sets out what the absence of that lock costs. The star changes the dissemination structure itself rather than a per-message constant, and \cref{sec:eval-scalability} reports the message-count slopes it produces.

A Byzantine proposer can offer two proposals at one slot, and four rules that are always on keep honest validators from committing both, on the star and on the all-to-all path alike. First, a validator records one vote per slot and one content per proposal, across epochs and outside both view-change resets, before a vote leaves it, and since the simulator holds this record in memory, a deployment has to persist it. Second, every finalised result carries a commit certificate, a BLS aggregate over the proposal's content with its signer set, which one function checks on every route to finalisation. Third, each PREVOTE signs a digest of the proposer and the payload, and an honest validator votes only on a payload in its canonical encoding. Fourth, under pull catch-up each validator asks one peer every 2\,s for the certified results it lacks, which lets a validator that missed a commit recover it.

With these rules FlowNet holds a safety property under five assumptions, the first three of which are that at most $f$ seats are Byzantine, that BLS signatures are unforgeable with every key taken from the validator registry and never from a message, and that the content digest is collision resistant. The other two are that the vote record is written before a vote leaves a validator and is never lost, and that every route to finalisation passes through the certificate check. Under these assumptions no two honest validators commit different proposals at one slot, by a written quorum-intersection argument for every $n$ and every commit path. Model checking at $n{=}4$ up to six view rotations confirms it, with the conflict returning when the first or the second rule is removed. A replay through the implementation's message handlers at $n{=}4$, $f{=}1$ and the full quorum of three confirms it as well, since the handlers refuse every trace in which a Byzantine proposer offers two proposals at one slot. Above $n{=}4$ the written argument is the only evidence, we make no safety claim under stub cryptography, and on the weighted path the argument assumes the common weight table and Byzantine weight below a third of \cref{sec:design:weighted}. The commit rules come with liveness rules, among them a pacemaker that resumes rotation after a commit, which are shown only on named traces at $n{=}4$, and the code has no liveness theorem (\cref{sec:lim-liveness}). \Cref{sec:eval-safety-check} sets out what the safety-violation counts that we record do and do not test.

\subsection{The succinct weighted certificate: \texorpdfstring{$O(n)$}{O(n)} bits}
\label{sec:design:cert}

The leader-aggregation star drives message count to $O(n)$, but a committed result that carries a per-signer bitmap of a weighted quorum still grows superlinearly in bits, close to quadratically in the measurements of \cref{sec:eval-scalability}. Closing the gap to linear bits needs a certificate whose size does not grow with the quorum. Such a certificate is required, not merely sufficient, because a quorum whose weights change from epoch to epoch has no threshold-signature form with a fixed signer count, and so a standard-signature aggregate over it stays bitmap-bounded at $O(n^{1.84})$ bits. FlowNet closes the gap with the succinct weighted certificate, built over the hinTS scheme~\cite{garg_2023} and its Dyna-hinTS refinement~\cite{kate_2025} over BLS12-381 with a KZG commitment~\cite{kate_2010}. The certificate has a constant $720$\,B wire size and a constant verification cost across committee sizes, and the signer set can be recovered from it, so that slashing keeps signer identity. It is a real construction and not a cost model, with soundness from the full Dyna-hinTS argument over a reference string of the powers-of-tau form. The artefact derives that string from a fixed public seed so that runs reproduce, which means its trapdoor is known and its certificates measure size and cost and are not secure. A deployment would take the string from a multi-party ceremony. It rejects both forgery directions (an overstated signed weight and an inflated per-signer weight) through a submask argument ($C_{BW} \subseteq C_W$), which shows that the commitment to the signers' weights selects a subset of the committee's committed weights. On the weighted path the certificate proves that the signers together hold over two thirds of the weight in the epoch's weight snapshot (\cref{sec:design:snapshot}). Under the hard decouple it is formed over unit weights with the count threshold $\lfloor 2n/3 \rfloor + 1$, and so it tests the same quorum that the count decides. Its size on the wire is modelled in our runs, and followers verify the BLS aggregate of the commit certificate (\cref{sec:design:star}) and not the hinTS certificate. The prover does not check the threshold, which only the verifier does, and so we count every certificate that fails to prove or falls below its own threshold, which never happened in the runs of \cref{sec:eval-bits}. A count quorum also has no need of a weighted certificate for $O(n)$ bits, because a threshold signature over unit weights is already constant in size, as HotStuff's is. With the star and the succinct certificate together, the core reaches $O(n)$ communication in both messages and bits.

\subsection{Epoch-bounded weight snapshots and the aggregation tree}
\label{sec:design:snapshot}

Two supporting mechanisms complete the core, and the first is needed because the succinct certificate requires a weight table that is static within the round it certifies. FlowNet's epoch-bounded weight snapshot captures the consensus-weight map deterministically and activates it a configured number of epochs after capture, two by default. This keeps the table static within the round, as the succinct certificate requires. Second, for configurations that keep vote broadcasts instead of the leader-aggregation star, an aggregation tree gates those broadcasts onto the quorum-critical high-weight set, the highest-weight seats needed to reach two thirds of the weight, with a minimal-weight-quorum early stop that counts only the smallest high-weight subset clearing $2W/3$. That early stop acts on the weighted tally and not on the commit certificate. Under the refreshing snapshots the mean signer count of the certificate was 1.005 to 1.027 times the count quorum from $n{=}16$ to 512, and only with the weight map fixed is it weighted and smaller, at 0.52 to 0.99 times (\cref{sec:eval-msg}). We present the star as the deployed scalability path and the tree as the intermediate point that the scaling study traverses (\cref{sec:eval-scalability}).

\section{The two-layer approach and the contribution}
\label{sec:reframe}

As \cref{sec:introduction} set out, the evaluation campaign found that delegation weight should not decide the consensus quorum (\cref{sec:eval-sec-dwc}), because reading it there creates the weight$\neq$count attack of \cref{sec:model:attack}, which the soft mitigations we tried only bound. This finding led us to a two-layer approach in which the layers are cleanly separated. The first is the consensus core (\cref{sec:design}), a conventional SOTA BFT protocol whose quorum reads count, not weight, and whose communication the leader-aggregation star brings to $O(n)$ (\cref{sec:design:star,sec:eval-scalability}). Delegation weight is lifted out of the quorum entirely and becomes the substrate of the second layer, the verifiable liquid-democracy tally layer, and the two layers meet only where a committed block carries the tally's commitment, which every vote signs (\cref{sec:reframe:security}). The same delegation graph also serves as the accountability graph along which security penalties propagate. This section states the two-layer approach and the two mechanisms that carry it, which are the hard architectural decouple (its security half) and the verifiable tally layer.

\subsection{The hard architectural decouple: delegation as accountability graph, not quorum weight}
\label{sec:reframe:security}

The conceptual move is to separate two roles that the delegation graph had previously conflated. As a source of quorum weight, delegation weight is dangerous, because it is the direct cause of weight$\neq$count. As an accountability graph, by contrast, delegation is benign and useful, since it is the structure along which misbehaviour penalties should flow and the object that the tally certifies. FlowNet's hard architectural decouple keeps the second role and structurally removes the first. The hard decouple protects agreement on the log, the tally's signed commitment included, from delegation weight. It does not change who wins a vote, which concentrated delegated weight may still decide, as liquid democracy intends.

The hard decouple reduces to a single predicate, under which the quorum reads weight only when delegation-weighted consensus is enabled and the hard decouple is not armed. When the hard decouple is armed, the predicate is false even with delegation-weighted consensus on, and so each vote counts at the receiver-clamped $1.0$ and the quorum is the count threshold $\lfloor 2n/3 \rfloor + 1$, which delegation weight never enters. Since a high-weight/low-count coalition holds fewer than $\lfloor 2n/3 \rfloor + 1$ seats, it cannot carry a quorum however much delegation weight it holds, which means that weight$\neq$count is eliminated by construction rather than bounded. This holds because every finalised result carries a commit certificate that the receiver verifies before it finalises the result (\cref{sec:design:star}).

The attack-success fraction of \cref{sec:model:attack} shows the difference between bounding the attack and eliminating it. A path-reputation discount, a soft cap that multiplies a seat's delegated authorising power above its $1.0$ ballot by $1 - \mathit{decay}\cdot(1 - r)$ for seat reputation $r$, lowers the coalition's share, but it cannot reach the count bound, because it only reweights delegation weight and does not remove it. The measured shares are in \cref{sec:eval-sec-shares}.

Removing delegation weight from the quorum does not discard it, because the weight map stays resident and the committed block carries the delegation tally as a digest that the votes sign but the quorum does not consult. The committed result carries an optional tally commitment, built from the delegation tally. The proposer computes the commitment from its delegation registry and places it in the content that every vote signs, and each validator recomputes it from its own registry before voting and refuses a proposal whose commitment it does not reproduce. A commit certificate is then accepted only if the result's copy matches the signed one. A tally commitment that verified is therefore certified by the BFT quorum as the one that at least $f+1$ honest seats reproduced from their own registries, and its absence claims nothing. This is the sense in which consensus certifies the tally without reading it, since the commitment is signed but never enters the quorum, which counts one vote per validator. The certificate vouches for the tally of the delegation certificates those seats hold and not for a complete or current registry, because delegation has no total order, and the commitment is indexed by rank, not by named voter, and covers a single topic only. The binding holds under real BLS signatures, where above $n{=}4$ it rests on the written argument alone, and no model check covers it, because our model treats a proposal as an atom and has no tally in it. On the live chain the tally root is written by a transaction in a block that the quorum finalises (\cref{sec:eval-op-tally}), a path we did not examine for this binding, and \cref{sec:lim-core} states what the binding can cost in liveness.

Because the delegation graph survives as an accountability structure, two penalty mechanisms run over it without restoring quorum weight. Accountably attributing Byzantine misbehaviour, that is, provably identifying which validators equivocated so that they can be penalised, is itself an established line for BFT consensus~\cite{civit_2021,sheng_2021}. FlowNet's addition is to propagate the resulting penalties along the delegation graph, and never to feed delegation weight back into the quorum. In the first mechanism, a detected equivocation cascades a slashing penalty down the reverse delegation graph from the equivocator to its delegators, and in the second, the equivocator's reputation penalty back-propagates to the same delegators (\cref{sec:eval-sec-account} reports both). These are the uses of delegation that the two-layer approach endorses (penalties along the graph), as opposed to the one it forbids (weight in the quorum). Under the hard decouple a seat's reputation does not weight the quorum, and in the results we report it does not weight the choice of leader either (\cref{sec:design}), and so these penalties are a record of misbehaviour that an operator, or the opt-in minimum-reputation gate, can act on. They are not a loss of stake, and we have not measured a deterrent effect. Because the penalty falls on delegators, a delegate can also impose it on them by equivocating on purpose, which they can answer only by redelegating.

\subsection{The verifiable liquid-democracy tally layer}
\label{sec:reframe:tally}

The second layer must provide a population-scale, cycle-resolved and publicly verifiable transitive-delegation tally that rides above the $O(n)$ consensus core, and the verifiable liquid-democracy tally layer, FlowNet's central novelty, is the construction that provides it. Together with the consensus core, the hard decouple and $O(n)$ communication, this tally forms the four-way conjunction that \cref{sec:rw-conjunction} argues is FlowNet's novelty. In this layer, having no trusted tallier means that anyone can check the tabulation proof against the published commitments. The proof does not show that those commitments are of the enrolled electorate, which rests on the enrolment of \cref{sec:model:participants}, and the committee assumption of \cref{sec:model:trust} belongs to the core's weighted certificate and not to the tally proof.

\subsubsection{A segment-tree tally after Fan et al.}
\label{sec:tally:structure}

The tally is computed over a Merkle-committed delegation graph, using a segment tree over voters grouped by their resolved sink, with point updates and per-sink range sums, which adapts the Merkle-plus-interval-tree approach of Fan et al.~\cite{fan_2019}. Each delegation update is an $O(\log n)$ point update and each weight query an $O(\log n)$ range sum, and this logarithmic cost is what lets the layer scale past the population at which naive on-chain transitive tabulation tops out (\cref{sec:bg-ld}), with the measured advantage reported in \cref{sec:eval-tally-adv}.

\subsubsection{Cycle resolution}
\label{sec:tally:cycles}

A transitive tally has to terminate even when the delegation graph contains cycles, and FlowNet realises the abstention-on-cycle rule of \cref{sec:model:delegation} by condensing the delegation graph into its strongly connected components, after which each voter maps to a sink. The property the tally depends on is that termination is structural, not iterative, because the condensation of any directed graph is a directed acyclic graph. The component labels are computed once, at $O(n)$ cost, for each frozen snapshot (the delegation graph frozen for the voting window) and stay fixed within it, and so each update costs $O(\log n)$ with cycles handled and needs no fixed-point iteration that could fail to converge. Because a change that alters the components needs the labels recomputed at $O(n)$, the logarithmic cost holds for updates within a snapshot, while delegations accepted during the window take effect at the next one. The rule has a cost that an adversary can use. Weight delegated into a cycle abstains with it, which means that a delegate who closes a cycle with a confederate voids every ballot delegated to them without the delegators' consent. Because the graph is public, a delegator can see this and redelegate at the next snapshot, and the abstained weight is recorded and not silently dropped (\cref{sec:eval-op-ballot}), but the rule does not prevent it.

\subsubsection{The proof of correct tabulation}
\label{sec:tally:proof}

Because no tallier is trusted, what the tally publishes must let any party check that the deciding tally is correct. The tally therefore publishes a proof of three clauses: no sink is assigned more than its true routed weight (soundness); no weight is created, destroyed or moved (conservation); and the published sink set is exactly the set of deciding sinks (completeness). In the vocabulary of \cref{sec:bg-verifiable}, the clauses together state that the published outcome equals the result function $\rho$, here the transitive-delegation tally, applied to the recorded delegations. The relation $R_\mathit{tally}$ that encodes these clauses is proved by a folding~\cite{kothapalli_2022}/IVC~\cite{valiant_2008} prover with a transparent setup, which needs no trusted ceremony and one parameter set for each depth of the tally tree. The prover folds the tally circuit over the population four voters at a time and compresses the fold into one proof. A verifier derives the circuit, its parameters and the initial state itself and takes only that proof from the prover. If it accepts, the prover knows a population whose delegations, weights and cycle resolution satisfy $R_\mathit{tally}$ for the published tally root, total weight, commitments, topic and $n$, with each voter folded exactly once, although acceptance does not show who chose that population (\cref{sec:model:trust}). Because the proof covers one frozen snapshot of the delegation graph, a delegation that changes after the freeze takes effect at the next snapshot, which needs a new proof at the full cost. We also modelled the relation in the Temporal Logic of Actions (TLA${}^+$) specification language and checked it exhaustively with the TLC model checker~\cite{yu_1999}. The check covered every delegation, weight and topic configuration with weights up to two, which is 13{,}824 configurations for three voters and two topics. The same check covered 4{,}100{,}625 configurations for four voters and three topics and 60{,}466{,}176 for five voters and two topics. These spaces include direct votes, self-delegation, delegation cycles of every length and ballots outside the tallied topic. No configuration violated any of the seven invariants checked, which include conservation, abstention on cycles, topic scoping and completeness, and as a positive control the checker caught a planted fault that lets a cycle's weight leak to a deciding sink. The model covers the relation's clauses only, and so the check says nothing about the commitment layer (the Poseidon hashing~\cite{grassi_2021}, the Merkle openings and the circuit), which the circuit's own negative tests cover.

The technical content here is not the assembly of a tally algorithm with an off-the-shelf proof system, but the succinct proof of the transitive relation itself. The SCC cycle resolution proved inside the relation, which gives abstention-on-cycle, and the fold that holds one frozen population through every step are exactly what the transparent on-chain tally of Fan et al.~\cite{fan_2019} and the direct-ballot E2E-V voting line do not provide. These two components are what make the transitive relation provable succinctly rather than merely computable. The circuit-specific Groth16~\cite{groth_2016} backend we kept as a calibration baseline is $O(n \log n)$ in constraints (a fitted log--log slope of $1.18$) and produces a constant $192$\,B proof (\cref{fig:eval-crypto-constants}), but it is bound by memory. Its largest measured anchor is $n{=}8192$ voters at $\approx 199$M constraints on a $4$\,TB high-performance computing (HPC) node, and it exhausts memory at the next doubling. The folding prover supersedes the Groth16 backend because it never holds a proving key for the whole computation, and so its peak memory rises only slowly with $n$, to about 1.1\,GiB at one million voters, far below the wall that the Groth16 backend met. That is what let the million-voter instance run on one processor core with the tally circuit folded at every step (\cref{sec:eval-prover-scale}), under the qualifications on what its acceptance shows that \cref{sec:model:trust} states, and the Limitations (\cref{sec:lim-1m}) take up the latency of that run.

\subsubsection{Secret-ballot composition}
\label{sec:tally:secret}

The verifiable tally is public by design (\cref{sec:lim-privacy}), but the ballot-content half of privacy, which hides what a sink votes rather than the public delegation graph, composes over the certified powers. Under FlowNet's public-power-vector publication model, that composition is a settled construction. Homomorphic weighted aggregation, $\sum_i w_i\cdot\mathrm{Enc}(v_i)$ over the public $R_\mathit{tally}$-certified resolved-power vector, threshold-decrypts to exactly the certified weighted totals. The totals can themselves reveal a ballot, because the powers are public, and a sink whose power exceeds the combined power of the sinks below it is exposed by the totals alone. We have not measured how often the totals determine individual ballots under the skew of \cref{sec:lim-privacy}, and until that is measured the composition settles how to aggregate and not how much the result hides. The tally proof is unchanged, because the composition sits outside it as public group arithmetic applied after certification and nothing enters the proof. FlowNet aggregates homomorphically because the alternative, a mixnet that shuffles the encrypted ballots before decrypting them one by one, is ruled out under the same publication model and not merely slower. The weight that a mixnet must reveal in order to count re-identifies hubs, the delegates who receive many delegations, with certainty (posterior $1.0$) against the public power vector. The one piece that this composition needs before deployment is a ballot well-formedness zero-knowledge proof, because weighted aggregation amplifies a malformed ballot by its sink's weight. That proof is built as a disjunctive Chaum--Pedersen proof~\cite{cramer_1997}, on which the weighted aggregation is gated, and the gate also sits outside the tally proof. The Evaluation measures this composition's costs (\cref{sec:eval-privacy}), and the Limitations treat the coercion-resistance envelope of the public tally (\cref{sec:lim-privacy}).

\section{Evaluation}
\label{sec:evaluation}

We evaluate FlowNet against the three legs of the trilemma set out in \cref{sec:introduction} and against its verifiable liquid-democracy tally layer. After the methodology (\cref{sec:eval-methodology}), the subsections cover scalability (\cref{sec:eval-scalability}), efficiency (\cref{sec:eval-efficiency}), security (\cref{sec:eval-security}), the tally layer (\cref{sec:eval-ld-layer}) and an operational corroboration on a live chain (\cref{sec:eval-operational}).

\subsection{Methodology}
\label{sec:eval-methodology}

\subsubsection{The simulator and its cost modes}
\label{sec:eval-simulator}

All consensus-layer results were produced by a discrete-event simulator that we wrote in Rust for speed, so that committees of up to $n{=}512$ validators run on a single host. Every node of a run lives in one process, and every message, timeout and client request is an event on one time-ordered queue, with the simulated clock advancing only as events are processed. Reported latency and throughput are therefore simulated time, made up of the modelled message delays and the cryptographic cost charged to each operation, and apart from the operations that the Live mode below times on the host, they do not depend on how fast the host runs the simulation. The network layer draws per-connection latency, message loss and reordering from a seeded random-number generator, with a base latency of 20, 30 or 50\,ms and a loss of 0.1\% of messages in the cited cells, and every protocol is driven through the same Byzantine adversary envelope. We call one configuration of a parameter sweep, run for a stated number of replicates, a cell. Throughput is quoted either as measured, the simulator's own figure of a run's successes over its duration plus its drain (the time after the run in which no request is offered and committing finishes), or per simulated second, the same successes over the duration alone. We give both where the drain matters, because the pull catch-up of \cref{sec:design:star} lengthens the drain, to about a tenth of the run on the longest cells, which lowers the measured figure while successes and decisions stay the same. The simulator models wide-area latency variance and differences between operators instead of observing them, a threat to validity taken up in \cref{sec:lim-sim}.

The four reference protocols (PBFT~\cite{castro_2001}, HotStuff~\cite{yin_2019}, Streamlet~\cite{chan_2020} and Tendermint~\cite{buchman_2018}) reimplement their published designs as honest baselines, with none of FlowNet's optimisations ported into them and without request batching, which FlowNet uses (\cref{sec:eval-efficiency}), and we flag where a metric is FlowNet-only by design. The one deviation is that the HotStuff reference disseminates votes all-to-all rather than through the leader, and so the throughput and cryptographic-cost comparisons of \cref{sec:eval-efficiency} are against that implementation and not against a linear HotStuff. Each cell charges cryptographic cost in one of three modes, in which Live times real BLS operations on the host, Profile replays per-operation costs from a timing profile measured on one host, and Uniform charges a constant cost per operation. A Profile or Uniform run is therefore deterministic for its seed, while a Live run's charged costs can vary slightly from run to run. The safety results (the weight$\neq$count configurations, the 32 accountability cells and the confirmation cells of the cost-to-attack and larger-committee studies) were run under Live mode. The message and bit slopes and the wider safety and liveness sweeps used stub cryptography, in which signing and verification do no real work and their cost is charged from the Profile or Uniform model. These sweeps therefore do not exercise signature verification, but each study that ran them also ran real-cryptography confirmation cells. On the virtual machine described below, the Profile model under-charges real BLS by about six times, which raises absolute throughput under Profile above that of the same cell under Live, but changes no liveness outcome away from the edges of a sweep.

The simulator can also model contention for each validator's central processing unit (CPU), in which a validator's cryptographic work occupies its cores and its outgoing messages wait for a free one. Unless stated, this contention model is off, which means that each operation's cost lengthens the delay of its message but no validator queues for a busy core. It was set to a single core in the efficiency comparisons of \cref{sec:eval-efficiency}, in the real-cryptography cells of \cref{sec:eval-sec-cost,sec:eval-sec-account,sec:eval-sec-sybil,sec:lim-liveness} and in the reconciliation runs of \cref{sec:eval-op-reconcile}.

\subsubsection{The safety check and its controls}
\label{sec:eval-safety-check}

For every cited security cell and every scalability cell that carries a certificate we report no safety violation as a precondition, the expected outcome within the BFT bound, and not as a claim beyond it. The safety-violation count comes from a cross-node check, common to all five protocols, that fires when two nodes commit different decisions at the same slot. For FlowNet a cross-proposal check also compares, among honest nodes only, the decisions committed for one unit of work, which is either one leader's proposal in a given round of the commitment protocol or one batch of client requests. Because honest operation commits exactly one proposal for each such unit, two honest nodes that commit different proposals for it count as a violation even when the proposals carry different identifiers or sit in different epochs. The cross-node check cannot see such a conflict, because it keys each FlowNet slot by epoch and proposal identifier alone. A zero recorded under that key alone, or under a strategy that never offers an honest seat two proposals at one slot, does not test the conflict that the commit rules of \cref{sec:design:star} exclude, and for that conflict the written safety argument there is the evidence. With those commit rules in place we measured \cref{fig:eval-msg-slope,fig:eval-bits-slope,fig:eval-wcasf}, the efficiency ratios, the delegation-weighted collapse, the positive control below, the silent-seat floors, the larger-committee and equivocation cells of \cref{sec:eval-sec-cost}, the long-horizon accountability runs, the serial cost of verifying votes and the attack within the BFT bound of \cref{sec:eval-sec-shares}. The other results we cite, among them the honest throughput of \cref{sec:lim-liveness}, the effects of the accountability mechanisms in \cref{sec:eval-sec-account} and the operational runs of \cref{sec:eval-operational}, were measured before FlowNet had these commit rules, and each of their zeros is evidence only for its own adversary.

A positive control shows that the cross-proposal check fires end to end on the current code. We lowered FlowNet's quorum from $\lfloor 2n/3 \rfloor + 1$ to $\lfloor n/3 \rfloor + 1$ in a test-only build and made one of the $n{=}4$ seats a well-formed equivocating leader, whose conflicting proposals carry distinct identifiers, pass validation and decode. Honest nodes then committed conflicting proposals, and the cross-proposal check recorded them on 33 of 40 distinct seeds, a rate of 0.825 with a Wilson 95\% interval of [0.68, 0.91]. In a recheck of five seeds, the cross-node check recorded none of the conflicts that the cross-proposal check found. With the quorum unchanged, both checks recorded none on any seed while the cells kept deciding, which shows that this adversary reaches no conflict at the full quorum, while the evidence that no adversary can is the argument of \cref{sec:design:star}.

The prepare-equivocation strategy sends two versions of one proposal under the same identifier, which convicts the leader but cannot produce two conflicting decisions for the check to see. The envelope's equivocation strategy rewrites a proposal's identifier but not its contents, which leads FlowNet to drop the substituted proposal at validation. Under either adversary a zero is a record that no conflict was observed, which is weaker than a record that safety survived an attempt to commit conflicting values.

For this reason we added the well-formed equivocator to every cited cell whose adversary equivocated, voted twice or withheld and reran it under the cross-proposal check. Of the 72 long-horizon runs of the accountability composition (\cref{sec:eval-sec-account}) we reran the 54 that have a Byzantine seat, together with a comparison of the slashing on and off and one real-cryptography cell. All 335 runs of the first rerun and all 222 of the long-horizon rerun recorded no violation on either check. The well-formed equivocator did stall FlowNet in 46 of its 168 runs of the first rerun, however, and a run that commits nothing records what we call a vacuous zero. In the long-horizon rerun none of its 111 runs stalled, although 10 of them committed at under half the rate of their control. The stronger claim, of no safety violation under a well-formed equivocator, is made only for the cells in which it let honest nodes commit. These cells are \cref{fig:eval-wcasf}, the 32 accountability cells, the 47 long-horizon runs with a Byzantine seat that kept above half the control's rate, the cost-to-attack sweep up to six of 16 seats, seven of the eight cells of \cref{fig:eval-msg-slope,fig:eval-bits-slope} and the $n{=}64$ cells of \cref{sec:eval-sec-cost}. Everywhere else a zero records only that no violation was seen, and the zeros of the other seven long-horizon runs, which committed only 2 to 76 honest decisions, are near-vacuous.

\subsubsection{Campaign, reproducibility and hosts}
\label{sec:eval-provenance}

The consensus-layer question of whether liquid-democracy primitives can carry weight inside BFT consensus was tested by a systematic 28-study evaluation campaign, and later studies of the hard decouple, the accountability composition, the cost to attack, liveness at larger committees and the privacy axis extend it. Every reported value is tied to a committed sweep configuration or prover harness and to the commit at which it was measured. The one exception is the operational live-chain class (\cref{sec:eval-operational}), which runs FlowNet as a Substrate consensus engine on a separate deployment codebase and so rests on recorded runs of a four-node development network (devnet) rather than on re-runnable sweeps. The code and the recorded evidence are available from the author on request, and a public release will follow. The consensus simulations of the evaluation campaign ran on a 30\,GiB laptop. The later simulation studies, including the real-cryptography liveness cells, and the million-voter proof ran on a virtual machine with 16 virtual CPUs and 59\,GiB of memory. The largest Groth16 proving run used a 4\,TB HPC node, the only environment with enough memory for that backend at that scale.

\subsection{Scalability}
\label{sec:eval-scalability}

FlowNet reaches the $O(n)$ communication of modern BFT in message count and in total bits, where the naive all-to-all liquid-democracy variant sits at $O(n^2)$. The two axes are shown in \cref{fig:eval-msg-slope,fig:eval-bits-slope}, and because their slopes are counts of messages and bits, they do not depend on the cost mode under which the sweeps ran.

\fnfig{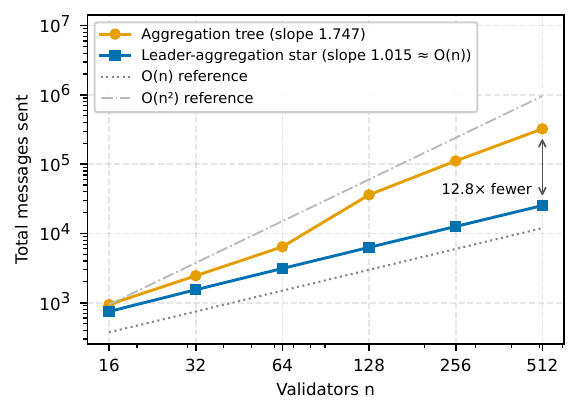}{0.75}{%
  Total messages sent against committee size $n \in \{16,\dots,512\}$ on log--log axes, for the aggregation tree (slope 1.747, with a 95\% interval of [1.54, 1.96] over one point per size) and the leader-aggregation star (slope 1.015, close to $O(n)$). At $n{=}512$ the star sends 12.8$\times$ fewer messages.
  Cells used stub cryptography with the Profile cost mode, seat weights proportional to $1/\text{rank}$, 12\,s runs at a 30\,Hz offered load and 5 replicates, which were identical, with the total messages sent recorded per cell. The tree is the aggregation tree of fan-out 4 under this cell shape, a churning arm with 66 to 2852 view changes as $n$ grows and not a tuned design. The star was also run with the hard decouple armed, which gives the same slope on this honest grid.}{fig:eval-msg-slope}

\fnfig{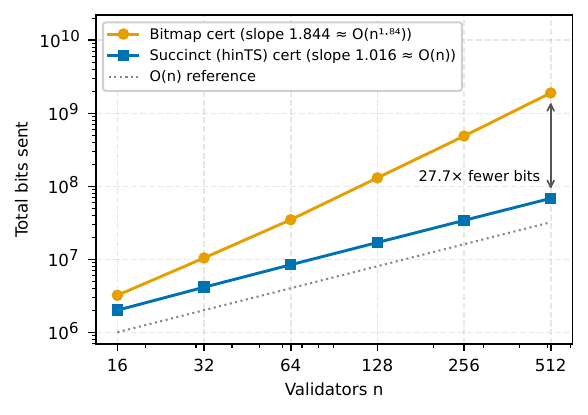}{0.75}{%
  Total bits sent against committee size $n$ on log--log axes under the leader-aggregation star, for the bitmap-certificate arm (slope 1.844, $\approx O(n^{1.84})$) and the succinct hinTS-certificate arm (slope 1.016, close to $O(n)$). At $n{=}512$ the succinct arm sends 27.7$\times$ fewer bits with the modelled certificate.
  The plotted curves are the measurement whose slopes the text reports, and the star's bits behind \cref{fig:eval-msg-slope} equal them at every $n$.
  The plotted succinct arm uses the modelled 1040\,B constant-size certificate, and the real hinTS-family certificate is smaller, at 720\,B (\cref{sec:eval-constants}).
  Cells used stub cryptography with the Profile cost mode, 12\,s runs at 30\,Hz, arms with and without the succinct certificate and 5 replicates, with the total bits sent recorded per cell. Cells were run with the hard decouple off and armed, and the two arms give the same slopes on this honest grid, while the certificate's size on the wire is modelled. Separate real-cryptography cells, run on the configurations in \cref{fig:eval-msg-slope,fig:eval-bits-slope}, recorded no safety violation under the envelope's equivocation strategy, a double-voting adversary and a withholding leader. Rerun with a well-formed equivocating leader under the cross-proposal check (\cref{sec:eval-safety-check}), seven of the eight cells committed and recorded no safety violation, while the eighth, at $n{=}16$ with one top-weighted Byzantine seat, stalled and so records a zero only vacuously.}{fig:eval-bits-slope}

\subsubsection{Message count}
\label{sec:eval-msg}

Moving the vote-dissemination topology from all-to-all to the leader-aggregation star (\cref{sec:design:star}) brings the message-count log--log slope down from the aggregation tree's 1.747, whose 95\% interval over one point per size is [1.54, 1.96], to 1.015, close to linear in the committee size. At $n{=}512$ the star sends 12.8$\times$ fewer messages. The slopes were measured with delegation-weighted consensus, the minimal-weight quorum and a seeded weight gradient, and on the same build the star gave the same message-count slope with the hard decouple armed, so that the quorum counts validators. The minimal-weight quorum stops the weighted tally early but does not shrink the commit certificate under the refreshing snapshots of \cref{sec:design:snapshot}, where the tree's certificate carried a mean of 1.005 to 1.027 times the count quorum $\lfloor 2n/3\rfloor + 1$ of signers from $n{=}16$ to 512. A trace build checked on every finalisation at $n{=}4$ and 16 that the certificate never fell below that quorum, while with the weight map fixed for the run the certificate is weighted and smaller, at 0.52 to 0.99 times the count quorum. Honest throughput recovers as the message count falls, and the star keeps pace with the 30\,Hz offered load of these 12\,s cells, committing 352 of the 361 requests issued at every $n$ from 16 to 512. That is 27.25 to 27.08\,tps as measured and 29.33\,tps per simulated second. The tree, by contrast, churns under this cell shape, with view changes rising from 66 to 2852 over the same range, and its throughput falls from 27.24 to 4.92\,tps as measured (29.33 to 5.33\,tps per simulated second). We therefore treat it as the intermediate point of the scaling study and not as a tuned design. As a liveness figure, this throughput holds only after the network stabilises and under an honest leader (\cref{sec:model:network}), and the liveness envelope at larger committees, including honest operation without a sudden loss of liveness to $n\le256$, is treated in \cref{sec:lim-liveness}. Charging the serial verification of each incoming vote to the leader's single core leaves this throughput unchanged, but it raises latency and view changes at $n{=}512$ (\cref{sec:lim-sim}). There that verification costs about 0.79\,s for each vote phase, and 1.58\,s for each certificate since two vote phases reach the leader for every certificate.

\subsubsection{Total bits}
\label{sec:eval-bits}

An $O(n)$ message count does not by itself give $O(n)$ communication, because each message may carry an $O(n)$-sized signer bitmap. With the bitmap certificate the total-bits slope is 1.844 ($\approx O(n^{1.84})$), which means that the $O(n)$ messages carry $O(n^{1.84})$ bits. Replacing the bitmap with the succinct weighted certificate, modelled at the 1040\,B size of the published Dyna-hinTS construction, drops the total-bits slope to 1.016, onto the message-count slope and close to linear. FlowNet therefore reaches $O(n)$ communication on both axes, with 27.7$\times$ fewer bits at $n{=}512$ under the modelled certificate and at least that with the real 720\,B certificate, and \cref{sec:design:cert} explains why a dynamically weighted quorum needs such a certificate. With the hard decouple armed, the certificate is formed over unit weights with the count threshold, and in that configuration we measured the same slopes, 1.016 for the succinct certificate and 1.845 for the bitmap, with a message-count slope of 1.015 in all four arms. That measurement has eight limits. The two configurations commit under different predicates, which an honest grid with no Byzantine seat cannot separate, and so the cells show how communication scales and not how the protocol progresses under attack. They used stub cryptography, the one real-cryptography cell is at $n{=}16$, and the binary was a branch build. The certificate's size on the wire is modelled, since a real certificate is formed to decide whether that size is charged but the broadcast does not carry it, and followers verify the BLS aggregate certificate instead. Finally, the certificate formed before this measurement attested an empty signer set, although the size charged was unaffected, and its prover does not check the threshold, which only the verifier does.

\subsection{Efficiency}
\label{sec:eval-efficiency}

FlowNet's efficiency gain is real, but its size depends on the baseline it is measured against. A decision is one client request committed at one node, counted the same way in every protocol. FlowNet commits client requests in batches while each reference protocol commits one request per consensus instance, so that FlowNet signs fewer than one message per decision and every throughput margin below measures batching together with signature aggregation. Against the individual-verify protocols (PBFT, Tendermint and Streamlet), FlowNet's BLS-aggregated verification cuts the per-decision cryptographic cost by 3--5 orders of magnitude. With every protocol at $n{=}16$ under the Profile cost model and the single-core contention model, FlowNet's throughput exceeds Streamlet's by at least 102.4$\times$, PBFT's by at least 290.7$\times$ and Tendermint's by at least 334.1$\times$ at a matched offered load of 2,000\,Hz. Against FlowNet's highest measured throughput the same margins are at least 511$\times$, 1{,}450$\times$ and 1{,}667$\times$, and every figure is a lower bound, because FlowNet served 290{,}029 of the 300,001 requests offered at its maximum and so never saturated in these runs. These ratios compare measured throughput with measured throughput, and since every protocol drains for about 3\,s in these runs, the ratios per simulated second agree with them to within 0.3\%. The individual-verify class does not aggregate signatures, however, and so it is a weak baseline for an aggregation scheme. Against HotStuff, which aggregates signatures too, FlowNet's throughput is at least 23.8$\times$ higher at the matched 2,000\,Hz and at least 119$\times$ higher against FlowNet's highest measured throughput. Its per-decision cryptographic cost is about 30$\times$ lower than HotStuff's at each of $n{=}16$, 32 and 64. A decomposition attributes that cost gap to FlowNet signing about 25--28$\times$ fewer protocol-phase messages per decision over the same three committee sizes, and not to aggregate verification or to FlowNet's delegation mechanism. Against the individual-verify class the gain is therefore the well-understood one of batching and signature aggregation, and not an efficiency result of liquid democracy.

\subsection{Security}
\label{sec:eval-security}

The security leg turns on the weight$\neq$count attack (\cref{sec:model:attack}), in which a high-weight/low-count coalition carries a quorum it does not numerically command once delegated weight enters the consensus quorum. We measure it by the attack-success fraction, the coalition's share of the quorum's authorising power, and \cref{fig:eval-wcasf} reports that fraction for three configurations of one cell. The sub-subsections take in turn the cost of weight inside the quorum, the shares under each configuration, the cost of attacking the full defence stack, accountability over the delegation graph and Sybil resistance.

\fnfig{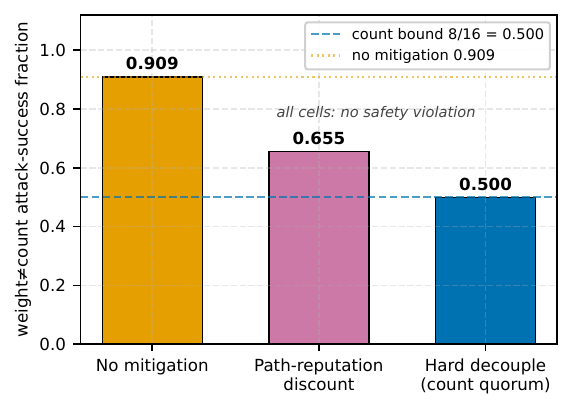}{0.75}{%
  Attack-success fraction for a high-weight/low-count coalition in three configurations, 0.909 with no mitigation, 0.655 under the path-reputation discount and 0.500 under the hard architectural decouple (count quorum).
  The coalition is eight of the 16 seats, each given delegation weight 9 and reputation 0.1, and so with no mitigation it holds 80 of the 88 weight units.
  The fraction is the coalition's share of the weight map installed at the start of the run, which under the hard decouple gives every seat weight 1, and so it is a static share and not an observed attack rate.
  The values reproduced exactly when the cell was rerun in 90 real-cryptography runs, with no violation on either safety check.
  All cells used real cryptography under the Live cost mode, $n{=}16$, a 100\,Hz offered load, 30\,s runs, 3 replicates and base seeds 31010 (no mitigation), 31025 (discount) and 31050 (hard decouple), with zero variance and no safety violation in any run.}{fig:eval-wcasf}

\subsubsection{Delegation weight inside the quorum}
\label{sec:eval-sec-dwc}

The evaluation campaign found that delegation weight in the quorum was first inert and then harmful. For as long as the receiver clamped every vote to one, the weight was computed but could change no decision, and once the quorum consumed it, it opened the weight$\neq$count exposure of \cref{sec:model:attack} and cost throughput. With a concentrated weight gradient and the dominant-weight seat silent, in a cell run under the Uniform cost model, turning delegation-weighted consensus on collapses honest throughput from 100.50 to 16.75\,tps per simulated second, or from 94.77 to 15.79\,tps as measured. This 6.0$\times$ collapse was measured over 10 seeds, with no safety violation in either arm. The collapse occurs because the weighted two-thirds quorum cannot form without the silent dominant seat, while a count quorum forms off the honest majority. Reputation was given no stronger role than delegation weight, since it weights the quorum in none of the configurations we report (\cref{sec:design}), and where it discounts delegation weight it bounds the attack without removing it (\cref{sec:eval-sec-shares}).

\subsubsection{Soft mitigation and the hard decouple}
\label{sec:eval-sec-shares}

In this $n{=}16$ cell, eight seats are given delegation weight 9 and reputation 0.1 and form the high-weight/low-reputation coalition, while the other eight, including the four Byzantine seats that equivocate in the proposal phase, are given weight 0 and reputation 0.9. Each seat also counts its own ballot, which with no mitigation gives the coalition $8 \times (1+9) = 80$ of the 88 weight units, an attack-success fraction of 0.909. Applying the path-reputation discount, which clamps the authorising power of a high-weight/low-reputation seat at source, suppresses the fraction to 0.655, a 27.9\% relative reduction. Because the coalition's seats behave honestly in this cell, the fraction measures the power that the weight map would give them and not an attack that was run. At eight seats the coalition also sits above the BFT bound of five, and so the count bound shows that the hard decouple holds it to its seats and not that eight such seats would be safe. We therefore ran that attack within the bound in a separate cell, with five Byzantine seats, the BFT bound at $n{=}16$, holding 50 of 61 units of installed weight (0.82) and equivocating coherently under real cryptography for 30\,s. Under the weighted quorum no run committed conflicting proposals (0 of 3), but the runs stalled or slowed, with the full composition committing 4,580 to 15,572 decisions at 15 to 52\,tps as measured (17 to 57\,tps per simulated second) and the plain weighted quorum committing none. Under the hard decouple no run committed conflicting proposals either (0 of 3), and every run committed 37,168 decisions at 70.5\,tps as measured (77.4\,tps per simulated second). These zeros record that this attack reached no conflict and not that the weighted quorum is safe against it. The hard-decouple runs were identical, the host's input and output wait was 18 to 28\%, no positive control was run, the weight map was fixed for the run and only $n{=}16$ was tested.

Under the hard decouple every seat counts once, and so the attack-success fraction equals the coalition's seat share, 0.500, or 8 of 16. This is the count quorum of \cref{sec:reframe:security}, which eliminates weight$\neq$count by construction rather than bounding it. The evidence for the elimination is that construction, together with a unit test in which a high-weight/low-count seat carries the weighted quorum alone but not the count quorum, and not the sequence of shares in \cref{fig:eval-wcasf}. None of the three configurations recorded a safety violation under real cryptography, including when the four Byzantine seats ran the well-formed equivocator under the cross-proposal check, which committed in all 12 of its runs. In this cell, however, both quorum rules form in every epoch, which gives the no-mitigation and hard-decouple runs identical execution traces, and both committed 3030 successes (101.00\,tps per simulated second, 92.02\,tps as measured) with no view change. The hard decouple's zero is the record of a clean run in that configuration and not evidence that the count quorum is what kept the run safe. The security result therefore holds under the hard decouple, and it belongs to the architecture (the hard decouple together with accountability over the delegation graph) and not to delegation deciding the quorum, which is the leg's negative finding at the consensus layer.

\subsubsection{Cost to attack}
\label{sec:eval-sec-cost}

The full defence stack combines the hard-decouple count quorum, a floor on the number of distinct signers, a minimum-reputation gate on delegation certificates, cascade equivocation-slashing and reselection fairness, which excludes recently timed-out leaders from reselection for a few epochs. A cost-to-attack analysis of this stack corroborates the elimination independently. Under the count quorum, stacked delegation weight buys the attacker nothing, and in a cell with a five-seat coalition the attack-success fraction stays at that coalition's seat share of $5/16$ whatever its weight, while in the same runs with the defences off it rises to $0.97$. No safety violation was recorded across the swept budget, which we report as an observed outcome over the swept runs and not as a safety guarantee beyond $n/3$. In those runs a prepare-equivocation or double-voting adversary pushed past one third of the seats did not deny liveness, because equivocators are excluded as leaders and such seats still cast valid votes. Run again under the cross-proposal check, the double-voting arm also recorded no safety violation, and a well-formed equivocator recorded none up to 6 of 16 seats, one past the BFT bound, under stub and real cryptography with every run committing. That adversary does cost liveness, since it cuts throughput at 6 of 16 seats and stops it at 8, which makes the zero of the cell at 8 seats a vacuous one. The cheapest attack the budget buys is a silent coalition, which, with requests routed correctly, let honest nodes commit with up to $\lfloor n/3\rfloor$ silent seats, or 5, 10 and 21 seats at $n$ = 16, 32 and 64, but not with 11 at $n{=}32$. These counts come from three identical stub runs of one configuration, and so they are an observation and not a protocol floor. At larger committees the coalition stops decisions earlier, from 36 seats at $n$ = 128 and 256, where leader rotation sets the limit, and \cref{sec:lim-liveness} gives these liveness edges counted on honest nodes only. The figure of 36 seats and the equivocation cells of this subsection come from a build that routed every client request through the first sorted seat, which is Byzantine in these cells, and their liveness figures carry that limit. A prepare-equivocation adversary one seat past the BFT bound, by contrast, is convicted and skipped, leaves throughput flat at $n\le256$ under real cryptography and records no safety violation. All three real-cryptography runs at each of $n$ = 64, 128 and 256 committed 5{,}959 successes (99.32\,tps per simulated second, 90.29\,tps as measured). A well-formed equivocator at the same count also recorded no safety violation at $n{=}64$, under stub and real cryptography with every run committing. At $n{=}128$ with 43 seats, one past the bound, the cell committed only 1 or 2 honest decisions in 240\,s, which means that its zeros there hold only just and only against this adversary. At $n{=}256$ with 86 seats it committed nothing in 240 or 480\,s, which leaves its zeros vacuous, and not because the runs were too short (\cref{sec:lim-liveness}).

\subsubsection{Accountability over the delegation graph}
\label{sec:eval-sec-account}

Under the hard decouple, delegation survives as the graph along which penalties propagate (\cref{sec:reframe:security}). Cascade equivocation-slashing fires 15 times per cell when on (against $0$ when off), and reputation back-propagation shifts the delegator-reputation snapshot from 0.397 to 0.385. The delegation-weight cap addresses the decision-quality concern of Kahng et al.~\cite{kahng_2018}, and we measure its effect by truth-tracking accuracy, our proxy for decision quality in the absence of a ground truth (the share of the realised quorum held by high-reputation seats). The cap moves this accuracy monotonically from 0.594 to 0.519 across the cap axis, with no interior optimum at this cell shape or at a second, wider gradient. The cap acts on the weight map of the weighted-quorum path and has no effect on the quorum under the hard decouple. All of these accountability mechanisms compose with no safety violation across 32 real-cryptography cells, and rerun with the well-formed equivocator under the cross-proposal check, all 32 committed and again recorded none. The composition also stays stable over long runs. With delegation-weighted consensus, reputation decay and cascade-slashing all active for up to ${\approx}$767k commits counted over all nodes, none of 72 runs under stub cryptography recorded a safety violation, and the main long-horizon cell reproduces exactly under real cryptography. We repeated the long-horizon runs on the build of \cref{sec:eval-sec-cost} that routed every request through the first sorted seat. With the well-formed equivocator in the 54 runs that have a Byzantine seat, and in the 54 coherent runs of the slashing on-off comparison at 60, 240 and 480\,s, the composition again recorded no violation on either check, and all 108 runs committed. The six runs with 19 of 64 seats Byzantine, however, committed only 2 to 13 decisions in 240\,s, and one $n{=}32$ run committed at a third of the control rate. One real-cryptography cell at $n{=}64$ with 19 Byzantine seats shows the same degradation, at 2, 11 and 2 decisions in its three runs, again with no violation. Against the cascade-off arm, total reputation drops by ${\approx}$0.185, which shows that the slashing has an effect. Under its own prepare-equivocation adversary, with the Byzantine count up to the BFT bound $f_{\max} = \lfloor (n-1)/3 \rfloor$, the same composition shows no loss of liveness and records no safety violation to $n\le256$. Throughput there stays flat at 90.29\,tps as measured (99.32\,tps per simulated second, since these 120\,s runs drain for 12\,s), reproduced on the same build with no safety violation in any run. These runs used stub cryptography with the Uniform cost model, and this configuration's real-cryptography confirmation at $f_{\max}$ has not yet been run. The well-formed equivocator, by contrast, stalls this composition at $f_{\max}$ at every $n$. At $n{=}128$ and $256$ the 38 and 76 Byzantine seats that stall it are below one third of the seats but hold 34.7\% of the delegation weight, above the one-third threshold of this weighted configuration (\cref{sec:model:trust}), which leaves its zeros there vacuous.

\subsubsection{Sybil resistance}
\label{sec:eval-sec-sybil}

Resistance to a Sybil or weight-inflation coalition among the validators follows from the count quorum (\cref{sec:reframe:security}) and does not depend on detecting the Sybils, while Sybil voters are excluded by enrolment (\cref{sec:model:participants}). FlowNet also carries a behavioural Sybil detector, but the detector is advisory and never gates a consensus decision, which an off-versus-on control confirms by leaving every consensus metric (throughput, successful requests, decisions and safety) identical across three seeds, with only a $\pm 1$ change in one diagnostic counter. In simulation the detector catches more Sybils than the honest seats it wrongly flags in only $5$ of $20$ ($25\%$) randomised topologies when the simulator places synthetic delegations between seats uniformly at random. It reaches that operating point so rarely because uniform placement does not enforce the deployment premise that a Sybil, lacking real standing, receives no honest delegations. Once a correlated placement mode honours the premise by putting every injected delegation on the honest seats, the detector separates the two groups in $20$ of $20$ ($100\%$) topologies, against $3$ of $20$ ($15\%$) with the mode off. These runs used real cryptography, and the switch left their consensus metrics unchanged with no safety violation.

This $100\%$ is a measurement under the modelling premise and not a gain in detector quality, because the correlated mode makes the Sybils the isolated set by construction, and an isolation detector then separates them almost by definition. The $25\%$ figure under uniform placement therefore remains the characterisation of the detector.

\subsection{The verifiable liquid-democracy tally layer}
\label{sec:eval-ld-layer}

We evaluated the verifiable liquid-democracy tally layer on three axes, which are the per-update operation-count advantage that makes population scale tractable, the prover's executed scale and the cryptographic constants that keep verification cheap, and we close with the privacy boundary we measured for it.

\subsubsection{Tally advantage}
\label{sec:eval-tally-adv}

\fnfig{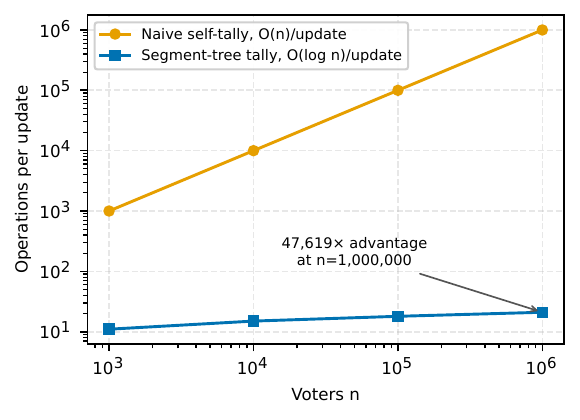}{0.75}{%
  Per-update cost of the verifiable tally against population $n$ from $10^3$ to $10^6$, comparing the naive self-tally $O(n)$ path with the segment-tree $O(\log n)$ path.
  The advantage, the naive cost divided by the tree depth, reaches 47{,}619$\times$ at $n{=}1{,}000{,}000$, where the tree depth is 21 (depths 11, 15, 18 and 21 at $n{=}10^3$, $10^4$, $10^5$ and $10^6$).
  The segment-tree curve counts the tree levels that each update rewrites, and the naive curve counts one operation per voter, the analytic cost of a linear re-tally.
  A timed benchmark of the built tree measured mean update times of 33, 61, 204 and 294\,ns at the four populations.}{fig:eval-tally-advantage}

The tally is built on a Merkle-committed interval or segment tree, which gives an $O(\log n)$ per-update cost. As \cref{fig:eval-tally-advantage} shows, at a population of 1{,}000{,}000 voters this structure has a 47{,}619$\times$ advantage in operation count over a naive $O(n)$ linear re-tally, a gap of more than four orders of magnitude. Membership proofs grow only as $O(\log n)$, from 332\,B at $n{=}10^3$ to 652\,B at $n{=}10^6$, over a thousand-fold increase in population. Delegation cycles do not change this cost (\cref{sec:tally:cycles}). The proof is recomputed for each published tally, at $O(n \log n)$ constraints (\cref{sec:eval-prover-scale}), and so the logarithmic cost is that of keeping the tally and not of proving it.

\subsubsection{Executed prover scale}
\label{sec:eval-prover-scale}

The production prover folds the tally circuit with Nova~\cite{kothapalli_2022} over the Pallas and Vesta curve cycle, in the two-curve form whose security Nguyen, Boneh and Setty prove~\cite{nguyen_2023}, through a pinned release of the \texttt{nova-snark} library. Each folding step takes four voters, and the finished fold is compressed into one proof, which a verifier checks against the published statement with parameters it derives itself, since the setup is transparent and needs no ceremony (\cref{sec:tally:proof}). We executed the million-voter proof at $n{=}1{,}048{,}576$ on this prover as 262{,}144 folding steps in 16 windows (contiguous runs of steps whose accumulators are handed on). The fold cost about 100 core-hours of one processor core at a peak resident set size (RSS) of 1.10\,GiB. Anyone who holds the published statement and the 11{,}789\,B proof can check it without the voter data or the prover, in 1.02\,s once the verifier's parameters are cached and in about 20\,s in a fresh process that derives them itself. The run took 4.34~days from launch to the final proof on one pinned core of a shared host. Other work on that host cost one window about 9\% of its wall-clock, and so the elapsed time is not a quiet-host figure. The verifier takes only the proof from the prover, and it refused every control of the run, which were a wrong root, total, commitment, topic or $n$, a tampered proof and a forged tally of the kind the replaced verifier accepted. The population was synthetic and regular, in that three voters in eight delegate, every delegation chain is one hop long, one voter in eight sits in a cycle of two voters and abstains, and every ballot has weight one on a single topic. It is therefore no model of a real electorate, but the step circuit depends on the depth of the tally tree and not on the shape of the delegation graph, so that the cost does not depend on this choice. Longer chains and cycles and a voter outside the tallied topic are exercised instead by the prover's tests at small $n$.

The proof's size depends on $n$ only through that depth, at 11{,}477\,B while the padded step circuit fits $2^{16}$ rows (depths 6 and 10) and 11{,}789\,B at $2^{17}$ rows (depths 14 and 20). Peak memory is not constant in $n$ either, since the fold's peak rises from 275\,MiB at $n{=}64$ to 428\,MiB at $n{=}16{,}384$ and 735\,MiB in a million-voter window. Even so, it stays far below the proving-key wall at which the Groth16 backend ran out of memory at $n{=}16{,}384$ on a 4\,TB node. Each window hands its accumulator to the next, and at small $n$ a windowed fold reaches the same final state as a single-stream fold, with both proofs verifying. The fold that this prover replaced had a verifier that accepted a forged tally, and so a third party could not check its proof. Against that fold, the sound fold costs 1.44 to 1.49 times as much per voter at this depth, or 354\,ms of window wall-clock for each voter. What acceptance of the proof establishes carries three qualifications, which \cref{sec:model:trust} states in full. At 262{,}144 folding steps its soundness rests on a heuristic and not on a theorem, acceptance does not show who chose the population, and the proof rests on a pinned library that we have not audited and on a composition that we argue but that no published theorem covers.

\subsubsection{Cryptographic constants}
\label{sec:eval-constants}

\fnfig{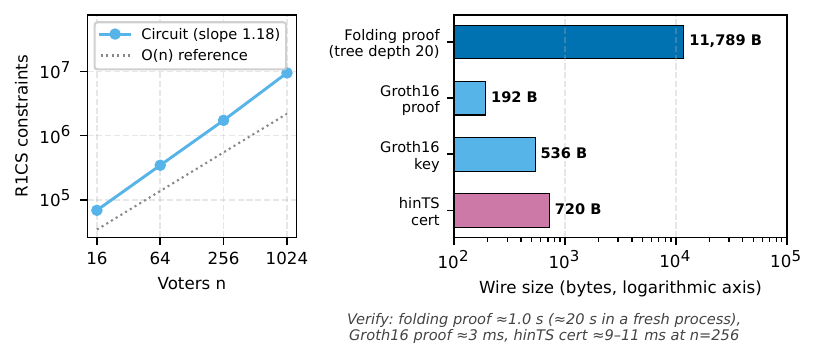}{1.0}{%
  Prover constants of the verifiable tally and the certificate constant of the consensus core, showing the Groth16 $R_{\mathrm{tally}}$ circuit (left) and the wire sizes of the succinct objects (right).
  The Groth16 circuit, counted in rank-1 constraint system (R1CS) constraints, is $O(n\log n)$, with a constraint log--log slope of 1.18 over $n$ from 16 to 1,024.
  The wire sizes are those of the production prover's folding proof, which is 11{,}789\,B at tree depth 20 (11{,}477\,B at depths 6 and 10). The proof checks in about 1.0\,s with its parameters cached (about 20\,s in a fresh process).
  The others are the $O(1)$ 192\,B proof of the Groth16 calibration baseline (verify $\approx$3\,ms, flat in $n$), its 536\,B verification key and the 720\,B hinTS succinct weighted certificate of the consensus core (verify $\approx$9--11\,ms at $n{=}256$, constant across committee sizes).
  The right panel plots these sizes as horizontal bars on a logarithmic byte axis. On this axis the folding proof, at 61 times the Groth16 proof and 16 times the certificate, sits more than an order of magnitude to the right of the other three.
  The constraint count is the only $n$-dependent cost of the Groth16 baseline.}{fig:eval-crypto-constants}

The production proof is larger and slower to check than the proof of the Groth16 calibration baseline, and each backend does better on one axis. The Groth16 proof is 192\,B and checks in about 3\,ms, flat in $n$, over an $O(n\log n)$ $R_{\mathrm{tally}}$ circuit (slope 1.18, \cref{sec:tally:proof}), but its proving key confined it to $n{=}8192$ voters on a 4\,TB node, and so it cannot be produced at one million. The folding proof reaches one million voters at a peak of about 1.1\,GiB, at 61 times the size of the Groth16 proof and with a check that takes 1.02\,s at that population once its parameters are cached (\cref{sec:eval-prover-scale}). The remaining constant of \cref{fig:eval-crypto-constants}, the 720\,B real hinTS-family succinct weighted certificate of \cref{sec:design:cert}, belongs to the consensus core and not to the tally layer. In the simulator it sets the size of the star's committed-result broadcast and is formed by a real call to its prover, but it is not carried on the wire, where followers verify the BLS aggregate certificate instead. The Groth16 proof and the certificate are both $O(1)$ in size, which leaves the circuit's constraint count as the only $n$-dependent prover cost of the Groth16 baseline, while the folding proof's size depends on $n$ only through the depth of the tally tree.

\subsubsection{Privacy scope boundary}
\label{sec:eval-privacy}

FlowNet's tally is verifiable but not private, and \cref{sec:lim-privacy} reports the privacy envelope we measured for it. The secret-ballot composition of \cref{sec:tally:secret} adds one measured cost, the well-formedness proof applied to every ballot before weighted aggregation, which takes $\approx$246\,$\mu$s/option to prove and $\approx$303\,$\mu$s/option to verify, $O(k)$ in the number of options $k$ and independent of $n$.

\subsection{Operational corroboration on a live chain}
\label{sec:eval-operational}

The simulation and folding-prover results are corroborated by an operational deployment of FlowNet as a real Substrate consensus engine on a four-node devnet, run on the laptop of \cref{sec:eval-provenance} under real BLS. The deployment shares FlowNet's protocol and cryptography code with the simulator, and so it is a second execution path and not an independent replication. In this deployment the building blocks evaluated in simulation run as a live chain instead of a modelled schedule. Its runs are honest, or carry named Byzantine adversaries within the BFT bound where stated, under an application load of up to $P{=}2{,}000$ ballots per cycle. By default the shares of the election key held by its $m$ trustees all sit in one process, although the joint election secret is never materialised, and a dedicated distributed-trustee cell (\cref{sec:eval-op-ballot}) runs the trustees as separate processes, one per share. These runs corroborate the building blocks and do not replace the simulation and folding-prover measurements above, which remain the paper's measured results.

\subsubsection{Consensus on a live chain}
\label{sec:eval-op-consensus}

FlowNet finalises real blocks as a Substrate consensus engine under real BLS and attaches its quorum certificate to each block as a justification, Substrate's finality proof for that block. Within the $f{=}1$ bound it stayed live under a withholding leader, because the pacemaker rotates past the silent seat, and under a validator that signs conflicting votes every node finalised the same block in every epoch, with duplicate votes rejected. The delegation-weighted two-thirds quorum and reputation-weighted leader election both run on the chain, with the weight consumed rather than decorative. With a dominant-weight seat silenced the weighted quorum stalls, as it should, while a count quorum would finalise, which is the live-chain counterpart of \cref{sec:eval-sec-dwc}. A four-node chain cannot, however, construct the $n{=}16$ coalition of \cref{sec:eval-sec-shares}. Safety and liveness hold throughout the grid of adversary-free runs across refresh cadences and reputation gradients, with the committed tally root reconciling against an independent oracle in every cell. They also hold under combined application-layer and Byzantine election load within the BFT bound, with no fork in any cell.

\subsubsection{The verifiable tally on a live chain}
\label{sec:eval-op-tally}

On the live chain the tally root that the off-chain folding prover computes reconciles byte for byte to the root the operational chain commits, with no change to the consensus, codec or wire format. Each cycle's proof is stored on chain as a permanent artefact that a syncing party fetches from chain state alone, with no dependence on live gossip or prover lag. These runs used the folding verifier that preceded the one of \cref{sec:tally:proof}, which accepted a tally that no fold produced, and so they show that the proof is produced, carried and stored on a live chain. The chain has since adopted the sound verifier of \cref{sec:tally:proof}, under a proof bound raised to 16\,KiB that admits the 11{,}789\,B proof of \cref{sec:eval-prover-scale}. Because a sound proof does not say who chose the population, the chain accepts certified weights only from a signed call by an active validator, which every seat checks against the weights it derives itself. A single validator that binds a wrong population first can still stall that cycle's tally, while the chain keeps finalising. On a four-seat distributed stack, every seat refused three forged tallies in the live test, a zero-fold forgery, a valid proof over a wrong population and a tampered proof, with no total claimed for any of them, and the chain refused a bind signed by a non-validator. An honest cycle on the same stack was certified, with its per-option totals conserving the weights at 300 against 300. The combiner's own rejection is tested only by a regression test in Rust, because in the live test every seat withheld its share of a forged cycle and the combiner had nothing to combine. On this hardware the earlier prover kept pace with $P{\approx}10{,}000$ ballots per cycle, a ceiling set by the time it took to prove and not by consensus, the on-chain read path or memory. The ceiling has not been measured again on the current prover, whose cost lies in different operations (\cref{sec:lim-1m}). As an operational envelope, this ceiling is distinct from, and does not bound, the offline million-voter fold of \cref{sec:eval-prover-scale}.

\subsubsection{The secret-ballot composition on a live chain}
\label{sec:eval-op-ballot}

The secret-ballot E2E-V composition runs operationally under real BLS and real threshold ElGamal, as an optional layer over the public core and not as a property of FlowNet's default publicly verifiable tally (\cref{sec:lim-privacy}). It has four parts. The first is a key-generation ceremony in which the joint election secret is never materialised, and the second is encrypted ballots gated by the well-formedness proof, with cast-or-audit (a voter may have a ballot opened to check it and then cast a fresh one). The third is a homomorphic weighted aggregate that threshold-decrypts only the per-option total, and the fourth is a receipt that shows a ballot was recorded as cast and counted as resolved through the delegation graph without revealing its content. The decrypted per-option totals reconcile to the committed root, with no individual ballot decrypted. On the distributed-trustee cell, which ran the $m$ trustees as separate processes, no single process reconstructed the joint secret or held another trustee's share, and this separation of the shares was realised on that cell only, while the default deployment ran with every share in one process. The composition gives individual verifiability of recording and universal verifiability of the count, with the chain, under the BFT bound, as the bulletin board (\cref{sec:model:trust}).

A voter verifies in $O(\log n)$ against the committed root of the ballot board, the public list of encrypted ballots, that their encrypted ballot was recorded and counted, while learning only the published totals and never which option their ballot favoured. Eligibility is enforced by removing ineligible ballots when the tally is computed, instead of by a per-ballot on-chain identity gate, which lets an enrolled voter prove eligibility when casting without revealing which enrolled voter they are. The committed root can optionally bind the full registered electorate by folding every voter to a deciding sink or a reserved abstention bucket, so that weight conservation is verifiable from the root and a delegating abstainer's weight is recorded rather than silently dropped. This composition sits outside the $R_\mathit{tally}$ proof and leaves it unchanged, but its receipt gives recorded-and-counted verifiability and not receipt-freeness, which stays among the open items (\cref{sec:lim-privacy}).

\subsubsection{Reconciling the simulator with the live chain}
\label{sec:eval-op-reconcile}

A dedicated reconciliation study ran the comparison in the other direction, taking the operational grid of adversary-free runs as the anchor and asking whether the simulator reproduces it. The simulator reproduces every behaviour it can express. These are the reputation-gradient tally skew, the relationship between refresh cadence and leader rotation within the refresh periods the simulator can represent and the safety-and-liveness floor at which all nine cells pass, and each tracks the operational anchor monotonically and reproduces exactly. These runs used real cryptography under the Live mode with the single-core contention model. Two behaviours do not reconcile, and naming them locates the simulator's limits. The first is the operational chain's weight-refresh period, which is longer than the simulator's single weight-snapshot clock can represent. The second is leadership, because in adversary-free runs the simulator chooses the leader round-robin by default, which is why the operational result's skew of leadership towards high-reputation seats appeared in the reconciliation only under adversarial equivocation-driven reselection. An opt-in reputation-weighted leader sampler for adversary-free runs, which we added after finding this divergence, reproduces that skew, raising the share of epochs led by the two highest-reputation seats from 0.333 under a flat reputation gradient to 0.526 under a concentrated one. The simulation findings are therefore corroborated by a live deployment wherever the two can be compared, and each divergence is traced to its mechanism.

\subsection{Summary}
\label{sec:eval-summary}

Across the three trilemma legs, FlowNet's communication is $O(n)$ in both messages and bits, its efficiency gain is real but, against the individual-verify class, belongs to signature aggregation and not to delegation, and its security holds once the hard decouple eliminates weight$\neq$count by construction. FlowNet's central novelty is the verifiable liquid-democracy tally layer that sits over this leader-based BFT core, a population-scale, cycle-resolved and succinct transitive-delegation tally that needs no trusted tallier and that, to our knowledge, no earlier system provides.

\section{Discussion}
\label{sec:discussion}

This section interprets the results, taking first the architectural lesson and the path to $O(n)$, then what is built and what is modelled, and last what the results mean for a deployment and for the reference comparison.

\subsection{Delegation belongs over consensus, not inside it}

The evaluation summary (\cref{sec:eval-summary}) supports an architectural conclusion that matters more than any single number in it. Wherever the studies put delegation weight inside the consensus quorum, the weight was either decorative, computed and carried but never consumed by the quorum, or, once it was consumed, the means of the weight$\neq$count attack. This is consistent with a simple reading, in which a BFT quorum is a counting argument, and re-denominating it in delegation weight, a quantity that an adversary can accumulate off-protocol, hands that adversary the lever the counting argument was designed to deny. This is not a claim against weighted quorums in general, because proof-of-stake protocols count stake in the quorum, Tendermint's validators vote with weighted power~\cite{buchman_2018}, and the weighted quorum of \cref{sec:design:weighted} is sound while the adversary holds under one third of the weight. What differs is how the weight is acquired. Stake is bonded capital that the protocol can slash and that changes hands slowly, whereas delegated voting weight costs its holder nothing, can be withdrawn or redirected within one voting window and concentrates on a few delegates by design. A fault bound stated over such a weight is one that a deployment can neither check nor enforce, and the count quorum replaces it with a bound over an admitted validator set. The two-layer approach (\cref{sec:reframe}) is the design response, which keeps the quorum a count and moves delegation to a verifiable layer over it, and the hard architectural decouple is the mechanism that enforces this separation in code. The elimination of the weight$\neq$count attack under the hard decouple is therefore evidence that the approach is a structural separation.

\subsection{Why the scalability levers behaved as they did}

The path to $O(n)$ communication was instructive in its negative steps. Three intermediate changes to the aggregation tree, one broadcasting the committed result to every seat, one drawing each leader from the high-weight set and one carrying stalled votes across a view change, were each sound and safety-preserving, yet none of them recovered throughput on its own. The throughput cap lay instead in how reliably each epoch's single proposal finalised under the leader-driven cadence. Only a change of vote-dissemination topology, the leader-aggregation star of \cref{sec:design:star}, moved both axes together. The succinct weighted certificate then closed the residual bits gap, and so for a deployment a linear message count is necessary but not sufficient for linear bandwidth, because a bitmap certificate over the weighted quorum leaves total bits near-quadratic.

\subsection{The verifiable tally: what is built and what is modelled}
\label{sec:disc-tally}

The verifiable liquid-democracy tally layer needs the most careful reading, because the line between what was modelled and what is built is easy to blur. The transitive-delegation tally itself (a Merkle and segment-tree engine after Fan et al.~\cite{fan_2019}, with FlowNet's own abstention-on-cycle resolution) is real and costs $O(\log n)$ per update, and the cryptographic relation over it is a real succinct proof, not a cost model. Its prover is a folding prover, which replaced a memory-bound circuit-specific Groth16 prover (\cref{sec:tally:proof}), and the million-voter proof peaked at about 1.1\,GiB, far below the proving-key wall that the Groth16 prover met, under the qualifications of \cref{sec:model:trust} (\cref{sec:eval-prover-scale}). The succinct weighted certificate and the tally proof are both real implementations. The certificate is built over BLS12-381 with a KZG commitment~\cite{garg_2023,kate_2010}, while the tally proof is the folding proof, built with a transparent setup over the Pasta curve cycle~\cite{kothapalli_2022,nguyen_2023}. Pasta is the Pallas--Vesta pair of elliptic curves~\cite{ecc_2020_pasta}, in which each curve's scalar field is the other's base field, so that a circuit over one curve checks the other's group arithmetic natively, as recursive folding needs. One reported number still rests on a model, the total-bits slope of \cref{sec:eval-bits}, which charges the certificate at the 1040\,B size of the published construction, and the built certificate, at 720\,B, is smaller.

\subsection{Deployment implications}

On a four-node Substrate devnet under real BLS the consensus properties held and the tally proof was produced, carried and reconciled on chain (\cref{sec:eval-operational}), which is consistent with the two-layer approach composing onto a running chain as well as holding in the model. On the tally side, every seat of a four-seat distributed stack also refused three forged tallies under the sound verifier. For the permissioned deployment frame of \cref{sec:model:participants}, serving a voter population up to the order of a million, with the proof following the vote at the latency that \cref{sec:lim-1m} sets out, the guidance to an operator is threefold. First, do not let delegation weight enter the consensus quorum, but commit the delegation tally with the agreed block, with its commitment signed by every vote, and keep the quorum a count, which removes the weight-concentration attack structurally and leaves the core's safety resting on the count quorum alone. Second, if bandwidth at scale matters, adopt the leader-aggregation star with a constant-size certificate. That certificate is the succinct one, which we measured at $O(n)$ in both messages and bits with the hard decouple off and armed (\cref{sec:eval-bits}). With the decouple off it is the weighted certificate that a weighted quorum needs, and armed it is formed over unit weights with the count threshold, where a standard threshold signature would also serve. Third, treat the verifiable tally as the deliverable that distinguishes this design from a standard BFT chain with a governance module added on. It gives anyone who holds the published commitments a succinct proof that the published outcome is the transitive-delegation tally of the committed population, with cycles resolved and no trusted tallier, while whether that population is the enrolled electorate rests on enrolment (\cref{sec:model:trust}). We found no earlier delegated-governance system that obtains that property (\cref{sec:rw-conjunction}).

\subsection{The role of the reference comparison}

The four reference protocols~\cite{castro_2001,yin_2019,chan_2020,buchman_2018} were kept close to their published designs and given none of FlowNet's optimisations (\cref{sec:eval-methodology}), so that the cross-protocol comparison stays honest, and this discipline has a cost. FlowNet's efficiency gain against the individual-verify protocol class is large, but against HotStuff, which also aggregates signatures and in our harness runs all-to-all, the figure is more modest, and that gap comes from FlowNet signing fewer protocol-phase messages per decision and not from delegation itself. We rest the efficiency claim on the HotStuff comparison because it is the fairer one, and for the same reason the scalability evidence the paper rests on is FlowNet's own $O(n)$ slopes, which match the message count of a textbook $O(n)$ protocol, and not any ratio against this harness's references.

\section{Limitations and threats to validity}
\label{sec:limitations}

The limitations below concern the latency of the million-voter proof, the simulator basis of the consensus measurements, liveness at larger committees and the soft mitigations of the weight$\neq$count attack. They also cover what the tally proof leaves open, the conventional consensus core, which commits off a single QC without a lock, with its comparison-relative efficiency gain, and the privacy envelope, and each bounds how a result should be read. One further limitation, the cost of abstention-on-cycle, which lets a delegate who closes a cycle with a confederate void every ballot delegated to them, is stated with the cycle rule in \cref{sec:tally:cycles}.

\subsection{The latency of the million-voter proof}
\label{sec:lim-1m}

The million-voter result rests on one executed proof of that size on the sound prover and not on a projection, in which every window, the final proof and every control of the run held. It is a single run on one pinned core of a shared host, which establishes feasibility but is not a variance study, and its elapsed time of 4.34~days belongs to that configuration, since other work on the host cost one window about 9\% of its wall-clock. Checking the proof is quick by comparison, at 1.02\,s once a verifier holds the parameters and about 20\,s in a fresh process (\cref{sec:eval-prover-scale}), and so what a deployment has to absorb is the time to produce the proof and not the time to check it. Anyone who holds the full delegation data can instead recompute the tally in the clear, which took about 21 minutes for the million-voter population on the same host. The proof matters to a verifier that does not hold that data, such as a light client or a validator that checks the result against the published commitments alone, while the commitments themselves are of a population whose choice the proof does not attest (\cref{sec:lim-binding}).

To make the system operational in a real-world setting, the proof would need to be produced roughly 25 times faster than in this run. At that speed it would keep pace with ballots cast over a polling period of a few hours. This factor is a projection from the measured cost per voter and not a measured path.\footnote{The run took 354\,ms of window wall-clock per voter. A proof that keeps pace with one million ballots over such a period has about 14\,ms for each. The factor therefore grows in proportion as the period shortens.} Until the prover reaches it, the plain count can be published when the vote closes, because the inputs of the public tally are open, and the proof can follow and confirm it. In the public tally a slow or absent prover therefore delays the proof without changing the result, since anyone may produce the proof from the same public inputs, which makes the prover a dependency for liveness and not for trust. The fold cannot simply be spread over more cores, because IVC is sequential and each step folds onto the output of the step before it. The routes to the speed-up are instead a fold that combines its steps as a tree, so that parts of it run in parallel, and faster multi-scalar multiplication, including on a graphics processing unit (GPU), and we have measured neither. Multi-scalar multiplication is the target because four of them make up 92\% of a folding step at the million-voter depth, while witness synthesis is about 2\%, which means that the parallel synthesis path that the replaced prover would have needed is not the mitigation. Nothing here claims that the tally proof can be produced in real time.

\subsection{An evaluation on a simulator, not a geo-distributed deployment}
\label{sec:lim-sim}

All consensus measurements come from the discrete-event simulator of \cref{sec:eval-methodology}, with a calibrated cryptographic-cost model, and not from a geo-distributed testbed. The simulator is what makes the cross-protocol comparison reproducible and fair across five protocols, but it models wide-area latency variance, message loss under load and operator heterogeneity instead of observing them. Its throughput and latency figures are therefore protocol-relative and not absolute deployment numbers.\footnote{One operational cost limits how far the at-scale figures carry to a deployment. On the operational substrate, a release micro-benchmark with real BLS put the cost of verifying a single incoming vote signature at $\approx$1.57\,ms and runs serially on the single thread that owns the consensus state. Each decision carries $2n$ incoming votes (a PREVOTE and a PRECOMMIT from each validator) and so costs $O(n)$ verifications on one core, or $\approx$314\,ms of serial verification per decision at $n{=}100$. At small committees this is under 1\% of the block interval, but the cost grows linearly with the committee and runs on one core. The simulator can charge this cost to each receiver's single core, and charging it leaves throughput and successful requests unchanged up to $n{=}512$, while it raises latency and view changes there (\cref{sec:eval-msg}). The reason is that the simulator's throughput counts the proposals committed within a fixed horizon, and so it does not show that a single-core leader sustains the star at $n{=}512$, where the demanded verification exceeds one core. The mitigation is a batched or parallel verify that fans out only the verify step and keeps the order in which duplicate and equivocating votes are checked and recorded on the owning thread. A naive parallel split would instead open a time-of-check/time-of-use hole in the equivocation-rejection rule.} Most of the safety results were nonetheless run, or confirmed at single cells, under real cryptography, the exceptions being the stub-only cells of \cref{sec:eval-sec-account}. A safety-violation count of 0 within the BFT bound records that the cited adversaries reached no conflict under a network that delays and loses messages at random, with the protocol logic run as it is. Such a zero is not evidence for the commit rule, because none of those adversaries offers one honest validator two proposals at one slot, and the evidence for safety is instead the written argument of \cref{sec:design:star}. No cited cell partitions the committee or schedules messages adversarially before stabilisation either, the regime in which a commit rule is most exposed, and what the check compares limits the zeros further (\cref{sec:eval-safety-check}). In a follow-on study to $n\le256$ the count stayed at zero in all 869 runs, and in the 282 runs of a rerun derived from that study it stayed at zero on both checks. Some of these zeros are vacuous, since with 86 of 256 seats equivocating the cell committed nothing, and with 43 of 128 the zeros of its few honest decisions hold only against an adversary that never offers an honest validator both proposals (\cref{sec:eval-sec-cost}). A geo-distributed deployment study is future work.

\subsection{Liveness at larger committees and at the BFT bound}
\label{sec:lim-liveness}

The code has no liveness theorem and its model has no progress property, and so this subsection reports where liveness was measured to fail and why. Three mechanisms limit it, of which the first two are the consensus timeout that each silent or failing leader costs before the rotation moves on and the exact quorum that the honest seats form when $\lfloor n/3\rfloor$ seats are silent, which needs every honest vote. The third is the well-formed equivocating leader, which fails like a silent one on the count quorum and whose seats can hold over a third of the weight on the weighted composition. The pacemaker's resumed rotation after a commit and the pull catch-up of \cref{sec:design:star}, which lets a node that missed a commit recover it, keep a run from stopping for good, but this is shown only on named traces at $n{=}4$ and has no theorem behind it.

Liveness at larger committees is limited by leader rotation and not by the weight$\neq$count exposure that the hard architectural decouple eliminates (\cref{sec:eval-security}), and a follow-on study located that limit by pushing the committee to $n{=}256$ and the Byzantine count to the BFT bound $f_{\max}$. Honest operation ran without a cliff (an abrupt loss of liveness as $n$ grows) to $n\le256$, at 984.3\,tps under the Profile cost model. Under real cryptography it ran at 152--171\,tps, and both figures are with the single-core contention model on.

A silent leader, however, is detected only by a consensus timeout. In the measured cells the silent Byzantine seats hold the first leader slots, and after five escalating view changes the pacemaker falls back to round-robin rotation, and so each silent leader in the block costs about one timeout before the first honest proposal. Within 60\,s under the Profile cost model this stalls the default configuration from 30 silent leaders at both $n{=}128$ and $n{=}256$, or from 35 with reselection fairness on (\cref{sec:eval-sec-cost}). The last live cells, with 29 and 34 silent leaders, commit at 16.68\,tps per simulated second (15.17\,tps as measured). The defence stack of \cref{sec:eval-sec-cost} stalls from 36 seats, in the stub sweep and identically under real cryptography, and all of these onsets lie well inside the BFT bound. Below the bound these stalls clear with time, since the runs with a block of $0.3n$ silent leaders are live by 180\,s. Below the onsets, throughput in the defence-stack sweep falls linearly with the silent count, by 202 successful requests or about one consensus timeout of live time per silent leader, on the same curve at every $n$. We measured these onsets with stub cryptography on a build whose router sent every client request through the first sorted seat, which is silent here, and on the same build the real-cryptography cell with 29 silent leaders committed 1{,}001 requests in 60\,s. A block of $0.3n$ leaders running the envelope's equivocation strategy stalls in the same way, because its substituted proposals are malformed and dropped at validation, which leaves its leaders acting as silent ones. The defence stack under prepare-equivocation has no such cliff, because equivocators are convicted and skipped without a timeout. We built a change that applies reselection fairness on the fallback path as well. It changes only which leader is chosen and is off by default, and it moved none of these onsets, under stub or real cryptography at $n{=}128$, because the fairness cooldown expires before the rotation returns to a seat.

A different limit acts at the BFT bound itself. When exactly $\lfloor n/3\rfloor$ seats are silent the honest seats form exactly a quorum, and so every quorum needs every honest vote, which the design intends and which leaves no slack. Counted on honest nodes only, with client requests routed to every seat, honest nodes under the defence stack reached at least one decision with up to 5 silent seats at $n{=}16$, 10 at $n{=}32$ and 21 at $n{=}64$, in each case $\lfloor n/3\rfloor$. With 11 silent seats at $n{=}32$ they reached none, and the progress at the bound is thin, with 17 honest decisions at $n{=}16$ in a 45\,s run and a single one, at 37.2\,s, at $n{=}64$. These counts come from three identical stub runs of one cell family, at 100\,Hz for 45\,s under the silent strategy and the full defence stack, and so they are observations and not a protocol floor or bound. An earlier floor of 4 at $n{=}16$ was an artefact of the simulator, which routed every client request through the first sorted seat, a silent one in these cells.

A well-formed equivocating leader, whose conflicting proposals pass validation, is a different case. In the larger-committee shapes no run committed with 38 of 128 seats or 76 of 256 equivocating, both below one third, where prepare-equivocation runs at full throughput. These 60\,s stalls reproduced on the build that routed requests through the first sorted seat, but a diagnosis showed that neither is a stall below one third on the quorum in use. On the count quorum of the defence stack a well-formed equivocating leader fails like a silent one, at the cost of a timeout, and so 38 such seats placed first in leader order delay the first honest leader to about 64\,s, which leaves the 60\,s run with nothing recorded. The same cell run for 300\,s finalised 23{,}433 requests at the full rate. With 76 of 256 seats the rotation takes about 140\,s, and in 240\,s that cell made 99 decisions from 141.2\,s, each reached by all 180 honest seats. On the weighted quorum of the composition of \cref{sec:eval-sec-account} the stall is permanent, but there the equivocating seats sit at the top of the reputation gradient and hold 34.7\% of the delegation weight, 38 of 128 and 76 of 256 alike. That share is above the configuration's one-third threshold (\cref{sec:model:trust}), with an honest weight of 131.65 against a quorum of 134.40 at $n{=}128$. Below that edge the cost is the same leader rotation, about 2\,s per Byzantine leader, which is how 25 of 256 seats cut throughput by about a third in that composition.

\subsection{Soft mitigations bound weight\texorpdfstring{$\neq$}{!=}count, and only the hard decouple eliminates it}
\label{sec:lim-softcap}

The path-reputation discount lowers the attack-success fraction by 27.9\% in relative terms with no safety violation (\cref{sec:eval-sec-shares}), a real but partial effect, and the delegation-weight cap moves truth-tracking accuracy monotonically, with no interior optimum at the configurations measured. The epoch-bounded weight snapshot keeps the weights fixed within a round, so that they neither churn nor go stale mid-round, but it leaves the exposure to the weight$\neq$count attack the same in every snapshot mode. An operator who wants the exposure removed must therefore adopt the hard decouple and accept that delegation weight then influences only the committed tally and not the quorum.

\subsection{What the tally proof leaves open}
\label{sec:lim-binding}

The folding verifier derives the tally circuit and its parameters itself and takes only a proof from the prover (\cref{sec:tally:proof}). We tested it against forged proofs whose hashes were honestly recomputed, including a tally that no fold produced and a step that violates each clause of the relation, and it refused every one. Besides the heuristic soundness at the million-voter depth and the public blinders of our artefact, which \cref{sec:model:trust} states, four items remain open. Acceptance shows only that the prover knows some population satisfying $R_\mathit{tally}$ for the published commitments. It says nothing of who chose that population or of whether it is the enrolled electorate, which a deployment has to attest by other means (\cref{sec:model:participants}). The compressed proof joins the fold to its final succinct argument through a composition whose soundness we argue but for which we know of no published theorem. It is also built on a pinned folding library that we have not audited, at a security level of about 125 bits and not 128. Finally, the folding circuit gained three checks, on a delegate outside the population, a negative weight and an edge outside the tallied topic, that the Groth16 calibration baseline does not yet carry, and so the two backends do not prove quite the same relation.

\subsection{The consensus core is conventional and commits off a single QC without a lock}
\label{sec:lim-core}

FlowNet's consensus core is deliberately conventional, a leader-based BFT core with the star message pattern of HotStuff~\cite{yin_2019}, and so we claim no novelty for the consensus protocol itself (\cref{sec:introduction}). The efficiency comparison is bounded in the same way, since against an aggregate-verify baseline, our all-to-all HotStuff reference, its gain comes from signing fewer protocol-phase messages and not from delegation (\cref{sec:eval-efficiency}).

The commit rules of \cref{sec:design:star} give the core a single vote per slot and a verified certificate on every result but no lock, and so the core commits off a single QC, with no round in which HotStuff locks a value before committing it. A slot whose votes split between two proposals therefore never commits and the rotation has to move on to a later slot, which is a liveness cost that HotStuff's lock avoids.

The tally commitment that every vote signs (\cref{sec:reframe:security}) brings a second liveness cost, since a validator refuses a proposal whose commitment it does not reproduce from its own delegation registry, and so honest validators whose registries disagree can stall a slot. That disagreement measures zero in the simulator, where the registry is written once, deterministically, at the start of a run, but it is unmeasured for a deployment, for which we built no remedy, and it limits liveness and not safety, since a refused proposal commits nothing.

\subsection{Privacy is a measured envelope, not a FlowNet property}
\label{sec:lim-privacy}

Finally, FlowNet's tally is verifiable, in that anyone can check its proof against the published commitments, but not private, because the delegation graph and the tally are open. Privacy is the complementary axis that the closest peer optimises, delegation privacy with a trusted tallier rather than verifiability with none~\cite{nazirkhanova_2025}, and on this axis we measured the scope boundary. A dedicated study measured exactly the delegation-half leakage of a tally variant that publishes each resolved weight but keeps the delegation edges private, which lets us state where the verifiable tally leaks and what a deployment can do about it. Throughout this subsection, ``coercion-resistance'' denotes the single-publication detection-advantage game, in which a coercer who observes one published tally must tell a voter's compliance from defiance, and not the full coercion-resistance notion of Juels, Catalano and Jakobsson~\cite{juels_2005}, which Civitas implements~\cite{clarkson_2008} and which the ballot-casting defences below address.

The detection advantage that a coercer obtains over a comply-versus-defy choice does not decay with electorate size, but plateaus at a constant set by the ambient delegation rate, $\approx$0.63 / 0.31 / 0.075 at delegation rates $p{=}0.3/0.6/0.9$. These figures assume delegation in-degrees drawn from a Zipf (power-law) distribution of exponent $1$, so that a few hubs receive most delegations. Coercion-resistance under a public tally is therefore governed by the delegation rate and not by scale. The published sink set also reveals participation perfectly, its total-variation distance (TV) reaching TV $=1.0$ at every size, which is a structural leak that no value-level mechanism removes. The measured deployment lever is coarsening, which publishes less detail. Publishing only the total deciding weight restores an advantage of $\le 0.1$ at any $n$, and it is the only output-side defence (a change to what the tally publishes) that also closes differencing, the inference of one voter's choice from successive published tallies. Bucketing, which rounds published weights into bands, is by contrast a false defence, and no output-side defence protects hubs. In particular, the coerced-hub channel, in which a coercer targets a hub whose published weight reveals its compliance, stays open under every output-side defence we measured. A follow-on study searched for a usable region of noise settings (a per-sink sensitivity cap $C$ and a privacy budget $\varepsilon$) that would both protect hubs and preserve the winner, and found none across the grid swept under the Zipf skew at every size. The study measured utility as winner preservation, the probability that the noised tally names the same winner. At protective $\varepsilon$ the highest winner preservation was $0.60$, and no cell reached an advantage below $0.23$ at a winner preservation of at least $0.95$. This is an empirical envelope over the measured regime, not a proven impossibility.

The output-side envelope bounds the value-level channels, holding the comply-versus-defy advantage to $\le 0.1$ and closing differencing by total-only publication, but it closes neither the participation leak nor the coerced-hub channel. The direction that addresses those two is the input side, the defences applied when ballots are cast. The coercion-resistance mechanics of Juels, Catalano and Jakobsson~\cite{juels_2005}, as Civitas implements them~\cite{clarkson_2008}, are built as library primitives and shown to run end to end on a four-node devnet. They comprise anonymous credentials, with fake credentials filtered out by $t$ of $m$ trustees through plaintext-equivalence tests (PETs), which test whether two ciphertexts encrypt the same value without decrypting either. Re-voting follows the last-ballot-counts rule, with every board entry posted in the same shape so that a re-vote cannot be told apart from no re-vote. Recent work replaces these credentials instead with fake keys under a single trusted tallier~\cite{jeong_2024} or with proof-of-burn and optional re-voting~\cite{dziembowski_2025}. The built mechanics close the input-side channels they target, and what remains open is deployment scale and the residual channels, since duplicate-credential removal is the classic $O(n^2)$ PET-pairs scheme (a linear-time version is not built) and the hub-coercion and longitudinal-differencing channels are untouched by the input-side defences. Receipt-freeness is therefore built but not yet closed at deployment scale, and it stays among the open items. Composing FlowNet's verifiable tally with such a privacy layer remains an open avenue, but it now has a measured target, and the envelope gives a direct rule for deployment, which is to default to total-only publication below the scale at which publishing each sink's resolved weight becomes safe.

\section{Conclusion}
\label{sec:conclusion}

This paper set out to determine whether liquid-democracy and reputation primitives can drive decisions inside Byzantine-fault-tolerant consensus, and a systematic evaluation campaign answered, at the consensus layer, largely no. Once delegation weight drives the quorum it either changes nothing or becomes the lever of the weight$\neq$count attack, and when a dominant-weight seat is silent it also cuts throughput by $6.0\times$. That finding led us to FlowNet's central contribution, the two-layer approach, in which a deliberately conventional BFT core, leader-based and with the star message pattern of HotStuff~\cite{yin_2019}, sits beneath a verifiable, population-scale tally of transitive delegation that the core commits but never consults.

The architecture produced three main results, the first two measured in a discrete-event simulator. For scalability, the leader-aggregation star paired with the succinct weighted certificate brings communication in messages and bits close to $O(n)$, with the hard decouple both off and armed, and with log--log slopes of 1.015 in message count and 1.016 in total bits. At $n{=}512$ it gives a $27.7\times$ bandwidth saving with the modelled certificate, while its honest-leader throughput keeps pace with a 30\,Hz offered load at 27.1\,tps as measured, or 29.33\,tps per simulated second. For security, in FlowNet's hard-decouple configuration the weight$\neq$count attack is eliminated by construction, and the attack-success fraction falls from 0.909 to the count bound 0.500. For the verifiable liquid-democracy tally layer, the $O(\log n)$ transitive-delegation tally holds a $47{,}619\times$ operation-count advantage over naive recomputation at one million voters. The million-voter proof needed about 100 core-hours and about 1.1\,GiB of memory at its peak. Anyone can check it against the published commitments in about 1\,s with the verifier's parameters cached or about 20\,s from a fresh start, and the run took 4.34~days from launch to proof on one pinned core of a shared host. Earlier work holds each of the four properties (the verifiable transitive tally, the BFT consensus core, the weight$\neq$count hard decouple and the $O(n)$ communication), two of them in full and two only in part. The novelty is that one built and benchmarked artefact provides all four, although we measured its $O(n)$ communication only in simulation, without an adversary and with a modelled certificate size, in both the configuration that counts delegation weight in the quorum and the hard decouple. The four were also shown in separate settings, because the million-voter proof was produced offline without a consensus run committing its root and the simulator's delegations are synthetic edges between validator seats, while the live chain carried at most about ten thousand ballots per cycle.

The lesson is architectural and is likely to transfer beyond FlowNet, namely that a Byzantine quorum should not be denominated in delegated voting weight, which unlike bonded stake is free to hold and quick to move, and that delegation should be expressed in a verifiable layer over consensus. For verifiable delegated governance this means building the consensus core from adopted state of the art, proving the delegation tally over it and keeping the two from contaminating one another. The prover has to become faster before its proof can keep pace with a real vote (\cref{sec:lim-1m}). The core's safety rests on four commit rules that are always on, with a written argument for every $n$ but model checking only at $n{=}4$ (\cref{sec:design:star}). The stalls we measured below one third of the seats were runs that ended before their first honest leader or weighted quorums whose Byzantine seats held more than a third of the weight. At exactly $n-f$ honest seats the simulator still records honest decisions in one stub-cryptography cell family, while the liveness rules are shown only on named traces (\cref{sec:lim-liveness}). FlowNet's building blocks are already corroborated on a live four-node Substrate devnet (\cref{sec:eval-operational}). The next step is a geo-distributed deployment study, which would turn the protocol-relative performance figures into absolute ones.

\printbibliography

\section*{Use of generative AI}
The author used Anthropic Claude, under his direction, to help develop the research software, run the experiments and draft and revise the text.

\end{document}